\documentclass[11pt]{article}
\usepackage[margin=1in]{geometry}
\usepackage[T1]{fontenc}
\usepackage{amsmath,amsthm}
\usepackage{newtxtext,newtxmath}
\usepackage{booktabs,graphicx,microtype,needspace,placeins,array,longtable}
\usepackage[round]{natbib}
\usepackage[colorlinks=true,linkcolor=blue!45!black,citecolor=blue!45!black,urlcolor=blue!45!black]{hyperref}
\usepackage{xcolor}
\usepackage{enumitem}
\setlist{nosep,leftmargin=*}
\newtheorem{proposition}{Proposition}

\newcommand{\ES}{\operatorname{ES}}
\newcommand{\E}{\mathbb{E}}

\title{Correlated Risk in Agentic Liability}
\author{Shuo Li Liu}
\date{November 30, 2026}
\begin{document}
\maketitle
\begin{abstract}
Insurance finances evidence from premium savings. We price claims and producer compensation jointly for a fixed covered portfolio under Knightian uncertainty. As the assessed tail narrows, the affordable unit cost of enforceable evidence falls at an inverse-logarithmic rate. Nonnegative compensation and a uniform cost-reduction bound give a linear upper bound on private production; an example attains this rate. An expected-loss threshold extends the bound to unequal means. Common-loss ambiguity exhausts the evidence budget before filling the tail. Under CARA participation, the procurement ceiling has a positive interior maximum and tends to zero at high risk aversion. A finite comparison bounds the affordable fee for enforceable delivery.
\end{abstract}
\section{Introduction}
Insurance finances evidence from premium savings. We derive how much precision those savings can buy. Funding fails when the evidence needed to assess the tail costs more than the available budget.

Shared models, software and infrastructure correlate AI losses; shared methods and labels correlate evaluation errors. Sets of joint laws with no prior represent this uncertainty. An association allocates a fixed covered book across architectures, agreeing with an insurer on evidence-contingent allocation and pricing before acquisition. Claims and producer compensation are priced together within a baseline budget that must cover setup, acquisition and incentives.

Three results determine this budget. First, a finite diagnostic with overlapping records across states loses its allocation value as tail mass $\tau$ approaches zero. Independent sources with bounded information per resource require order $\log(1/\tau)$ cost for useful precision, so the affordable unit price falls at the inverse-logarithmic rate. Second, nonnegative compensation and a uniform cost-reduction bound give a sharp order-$\tau$ ceiling on private production. Its ratio to the enforceable ceiling tends to zero under the same technology. Third, an admitted common-loss component exhausts the setup budget before filling the tail. Shared interpretation errors also limit the benefit of additional sources.

Tail assessment and risk aversion have different effects. With equal means and fixed tail mass, increasing the expected-shortfall weight weakly raises the procurement ceiling. Under CARA participation, the ceiling has a positive interior maximum and tends to zero at high risk aversion. An expected-loss threshold extends the private-production bound to unequal means. A finite comparison identifies when insurance finances a positive delivery fee but cannot fund private production.

\subsection*{Related research}
\citet{cabrales2013,cabrales2017,cabrales2026} link information demand to risk aversion. Multiple-prior preferences, catastrophe pricing and minimax information value provide the decision framework \citep{gilboa,dietz,sadler}. We fix the contract before evidence arrives. \citet{epsteinrecursive,epsteinlearn} study recursive learning under ambiguity. Chernoff information and expected-shortfall optimization provide the statistical and pricing tools \citep{chernoff,rockafellar,acerbitasche}.

Insurers finance shared security \citep{laszka}; private acquisition and reporting create agency costs \citep{carrolleffort,grombmartimort,gerardimaestri}. \citet{boyer2026} combines correlated losses, paid audits and insurer accounting; \citet{lilibgober2026} study learning incentives with bounded rewards and dynamic menus. Here acquisition changes the priced loss distribution, and the premium saving must cover producer compensation. Fixed financial opportunities isolate this effect \citep{barrieuelkaroui,zanjani,antinolfi}.

AI-insurance precedents include scenario-based pricing and insurance-funded interpretability \citep{bertsimasalgorithmic2022,bertsimasalgorithmic}, frequency--severity models and tail-capital charges \citep{liualgorithmic}, and actuarial architectures and assurance incentives \citep{szpruch,zhuagentic,zhunative}. \citet[Sections~4--6 and Appendices~EC.E--EC.F]{sanchezoperations} optimize prediction-error tolerances, license fees and risk sharing under CVaR constraints, calibrate contracts by inverse conformal prediction, and characterize the marginal value of predictive accuracy. \citet{iravani2026} study compensation for confident errors and the scope of autonomous guarantees. Here savings on a fixed covered book finance evidence about dependence. Joint pricing of claims and compensation separates the funding ceilings for enforceable and private acquisition.

\section{A contract for evidence and exposure allocation}
\label{sec:environment}
Hold public underwriting information, coverage, exposure and financial access fixed. The baseline buys no additional diagnostic. For any bounded liability $Z$, define ES at tail mass $\tau\in(0,1]$ by
\begin{equation}
\ES_{1-\tau}^P(Z)=\inf_{t\in\mathbb R}
 \left\{t+\tau^{-1}\E_P(Z-t)_+\right\}.
\label{eq:es}
\end{equation}
ES averages the upper tail, including fractional atoms, and gives $\ES_0=\E$. 
Fix $p\in(0,1)$ and an ES weight $0<\lambda\leq1$. There are $K$ architectures and a finite set $\Theta$ of unranked states. In state $\theta$, the vector of future unit payouts $X\in[0,1]^K$ has a law in a nonempty set $\mathcal N_\theta$. Every law satisfies $\E X_k=p$ for every architecture. The joint laws include common components and simultaneous failures. This payout representation comes from a large pool of conditionally independent binary claims with conditional frequencies $X_k$.

A finite record $S$ has state-conditional law $P_\theta$. Under every $\nu\in\mathcal N_\theta$, it is independent of future $X$ conditional on $\theta$, with the same record law for every within-state $\nu$. An allocation $a(S)$ in the simplex $\Delta_K$ yields payout $a(S)\cdot X$ with mean $p$.

A mean-$p$ unit liability has participation price $p+\lambda(R-p)$, where $R$ is worst-case ES. Before observing evidence, the parties agree on full record delivery, routing and pricing of the joint record--payout law. For fixed book $M$, the minimum tail charges without and with evidence are
\begin{align}
R^0_\tau&=\min_{a\in\Delta_K}\max_{\theta\in\Theta}
 \sup_{\nu\in\mathcal N_\theta}\ES^\nu_{1-\tau}(a\cdot X),\label{eq:jointstatic}\\
R^E_\tau&=\min_{a(\cdot)}\max_{\theta\in\Theta}
 \sup_{\nu\in\mathcal N_\theta}\ES^{P_\theta\otimes\nu}_{1-\tau}(a(S)\cdot X).
\label{eq:jointcontingent}
\end{align}
The gross premium saving is $V_E(\tau)=M\lambda(R^0_\tau-R^E_\tau)\geq0$, since the record can be ignored. For a design costing $\omega C_E$ and setup cost $F$, complete expenditure is
\begin{equation}
M\{p+\lambda(R^E_\tau-p)\}+F+\omega C_E.
\label{eq:completebudget}
\end{equation}
Funding requires $F+\omega C_E\leq V_E(\tau)$. Setup and procurement costs are fixed and paid once. The book is prefunded and receives no outside transfers.

\paragraph{Lower ES without better mean prediction.}
For each fixed routing rule and each admitted state and loss law,
\[
\E_{P_\theta\otimes\nu}[a(S)\cdot X\mid S]=a(S)\cdot\E_\nu X=p.
\]
Adding $S$ therefore does not improve a squared-error prediction of that rule's payout. Yet evidence can lower the tail charge: let the states have payouts $(p,B)$ and $(B,p)$, where $B$ is Bernoulli$(p)$. At $p=.2$ and $\tau=.1$, the optimal static tail charge is $.6$. A binary diagnostic with statewise error $.01$, independent of $B$, routes to the architecture it identifies as constant. Its payout probabilities at $0,.2,1$ are $.008,.99,.002$, yielding ES $.216$ and mean $.2$. The feasible saving is at least $.384M\lambda$. Funding requires this saving to cover acquisition and incentives.

\section{The precision that insurance can finance}
\label{sec:information}
\subsection{Overlapping records and the value of excluding states}
Define common record overlap and portfolio endpoints by
\[
O_E=\sum_s\min_\theta P_\theta(s),\qquad
L_\theta(a)=\sup_{\nu\in\mathcal N_\theta}
       \operatorname{ess\,sup}_\nu(a\cdot X),\qquad
r_\infty(T)=\min_{a\in\Delta_K}\max_{\theta\in T}L_\theta(a).
\]
For each possible record let $\Theta_s=\{\theta:P_\theta(s)>0\}$.

\begin{proposition}[Information value under joint loss ambiguity]
\label{prop:jointoverlap}
If $O_E>0$ and $0<\tau\leq O_E$, then
\begin{equation}
R^0_{\tau/O_E}\leq R^E_\tau\leq R^0_\tau,
\qquad
0\leq V_E(\tau)\leq M\lambda(R^0_\tau-R^0_{\tau/O_E})\longrightarrow0.
\label{eq:jointoverlap}
\end{equation}
For any finite experiment, including zero common overlap,
\begin{equation}
\lim_{\tau\downarrow0}V_E(\tau)=M\lambda
\left[r_\infty(\Theta)-\max_{s:\Theta_s\ne\varnothing}r_\infty(\Theta_s)\right].
\label{eq:jointsupport}
\end{equation}
Thus the limiting gain is positive exactly when every record leaves a robust endpoint problem with a strictly lower cost.
\end{proposition}

Averaging allocations over shared record mass and placing an ES density on that mass gives the bound. Compactness and bounded payouts give uniform convergence to each record's endpoint problem. Appendix~\ref{app:coreproofs} proves both statements.

State exclusion has value exactly when it lowers every record's optimized robust endpoint. For example, at $p=1/2$, let three states put equal probability on $v_\theta$ and $\mathbf1-v_\theta$, with
\[
v_1=(.9,.6),\qquad v_2=(.6,.9),\qquad v_3=(.6,.6).
\]
Use diagnostic laws $(0,.5,.5)$, $(.5,0,.5)$, and $(.5,.5,0)$. Each record excludes a state, but the record compatible with states 1 and 2 retains the static endpoint $.75$, giving zero limiting gain. The role of state exclusion in information valuation is established \citep{cabrales2017}; here the remaining robust portfolio problem determines whether exclusion pays.

\subsection{Choosing the precision and cost of evidence}
With two states, arbitrary finite $K$ and arbitrary within-state loss-law sets, perfect state information gives endpoint
\[
r^{\rm PI}_\infty=\max_{\theta=1,2}\min_{a\in\Delta_K}L_\theta(a),
\qquad \Delta=r_\infty(\{1,2\})-r^{\rm PI}_\infty,
\qquad \overline V=M\lambda\Delta.
\]
The nonnegative $\Delta$ measures the remaining allocation benefit after static diversification and loss-law uncertainty.

The association buys sources before observing records. A type $t$ has a finite record space, strictly positive laws $P_t,Q_t$, and an involution $\iota_t$ satisfying $Q_t(s)=P_t(\iota_t(s))$. These validated symmetric experiments allow arbitrary dependence within sources. Sources are mutually independent and independent of future payouts, conditional on the state. Type $t$ costs $\omega c_t$, where $c_t\geq c_{\min}>0$ and only finitely many types cost at most any given amount. Put
\[
J_t=-\log\sum_s\sqrt{P_t(s)Q_t(s)},\qquad
J_* =\sup_t J_t/c_t\in(0,\infty).
\]
The Chernoff information $J_t$ is the error exponent. Under the tilted law proportional to $\sqrt{P_tQ_t}$, impose the uniform variance bound
\begin{equation}
\operatorname{Var}\!\left(\log(P_t/Q_t)\right)\leq v c_t
\quad\text{for a finite constant }v.
\label{eq:tiltcondition}
\end{equation}
Reflection makes the tilted mean zero. A uniformly bounded log likelihood ratio implies \eqref{eq:tiltcondition}.

A design $d$ buys finitely many sources with total cost units $C_d=\sum_{t\in d}c_t$ and optimized full-record saving $V_d(\tau)$. For $F>0$ define
\begin{equation}
\Omega(\tau;F)=\max_d\frac{[V_d(\tau)-F]_+}{C_d}.
\label{eq:ceiling}
\end{equation}
This is the largest affordable unit price.

\begin{proposition}[The affordable cost of precise evidence]
\label{prop:sourcefunding}
If $0<F<\overline V$, then for sufficiently small $\tau$ the maximum in \eqref{eq:ceiling} is positive and attained, and
\begin{equation}
\Omega(\tau;F)\log(1/\tau)\longrightarrow J_*(\overline V-F).
\label{eq:sourcefunding}
\end{equation}
Every maximizing design satisfies
\[
\frac{C_{d^*}}{\log(1/\tau)}\to\frac1{J_*},\qquad
V_{d^*}(\tau)\to\overline V,\qquad
\frac{\sum_{t\in d^*}J_t}{C_{d^*}}\to J_*.
\]
For any $\varepsilon>0$, the cost share assigned to types with $J_t/c_t\leq J_*-\varepsilon$ tends to zero. If $\Delta=0$, a positive setup cost eventually rules out every design, even with free testing.
\end{proposition}

The tilted-law bound gives overlap at least $\exp\{-\sum J_t-\sqrt{vC_d}/2\}$. Proposition~\ref{prop:jointoverlap} excludes designs costing substantially less than $\log(1/\tau)/J_*$. Repeating sources with information per cost near $J_*$ attains the bound. Perfect state information bounds the saving. Appendix~\ref{app:sourceproof} proves attainment and the limits.

The coefficient separates allocation benefit, setup cost and information per cost. At a fixed positive $\omega$, sufficiently narrow tail assessment prevents evidence procurement; baseline insurance remains feasible.

\paragraph{Which change in tail assessment?}
The parameter $\tau$ selects the tail being assessed; $\lambda$ is the weight on its charge. They have different effects. At a fixed $\tau$, equal marginal means make the optimized ES saving on claims $D_d(\tau)=R^0_\tau-R^d_\tau\geq0$ independent of $\lambda$. Consequently
\begin{equation}
\Omega(\tau;F,\lambda)
=\sup_d\frac{[M\lambda D_d(\tau)-F]_+}{C_d}
\quad\text{is nondecreasing in }\lambda.
\label{eq:lambda_monotone}
\end{equation}
Each design ratio is nondecreasing in $\lambda$, hence so is its supremum. This comparison fixes the enforceable design menu, costs, book and tail mass. Proposition~\ref{prop:sourcefunding} varies $\tau$ at fixed $\lambda$; the CARA extension varies utility risk aversion at fixed book size.

\subsection{Why additional sources differ from additional observations}
Source $i$ has a labeling error $B_i\sim\operatorname{Bernoulli}(\eta)$ shared by its $n$ observations, each with an independent additional error of probability $\epsilon$. Errors across sources are independent conditional on the state. Costs are $c_n=c_0+c_1n$, with positive coefficients. For $0<\eta,\epsilon<1/2$, record information $J_n$ satisfies
\[
J_n\uparrow-\log[2\sqrt{\eta(1-\eta)}],\qquad J_n/c_n\to0.
\]
Information per cost peaks at a finite depth. If unique, that depth is the limit of optimal average depth, while source count grows in proportion to $\log(1/\tau)$. Any fixed source count loses its saving uniformly over depths. If $\eta=0$, consolidating independent observations in one source avoids repeated fees. Appendix~\ref{app:depthproof} proves these claims.

 \section{Common uncertainty and the funding threshold}
\label{sec:common}
\subsection{An error shared by all evidence sources}
For every design enlarge its product laws to
\[
P_d^\gamma=(1-\gamma)P_d+\gamma Q_d,\qquad
Q_d^\gamma=(1-\gamma)Q_d+\gamma P_d,
\qquad 0\leq\gamma\leq\bar\gamma<1/2.
\]
A shared error reverses every record's interpretation without changing the loss-law sets. The signal remains independent of future payouts conditional on the true state.

\begin{samepage}
\begin{proposition}[A funding bound with a shared error]
\label{prop:evidencefloor}
For $\bar\gamma>0$, every design's robust saving satisfies, when $\tau\leq2\bar\gamma$,
\[
0\leq V_d^{\rm rob}(\tau)
\leq M\lambda\{R^0_\tau-R^0_{\tau/(2\bar\gamma)}\}\longrightarrow0
\]
uniformly over source count, depth, and cost. A positive setup cost eventually prevents funding even if additional observations are free.
\end{proposition}
\end{samepage}
\begin{proof}
The admitted boundary experiment has overlap $2\bar\gamma+(1-2\bar\gamma)O_d\geq2\bar\gamma$. Its optimized saving bounds robust saving from above. Apply Proposition~\ref{prop:jointoverlap} and monotonicity of the static charge in the tail probability.
\end{proof}

Resolving the common error requires a reference experiment that identifies it and links it to deployment.

\subsection{A common loss shared by all architectures}
Now leave evidence laws unchanged. For a cap $\bar\delta\in[0,1]$, enlarge every future loss-law set to include
\begin{equation}
\nu_\delta=(1-\delta)\nu+
\delta\{p\delta_{\mathbf1}+(1-p)\delta_{\mathbf0}\},
\quad \nu\in\mathcal N_\theta,\quad 0\leq\delta\leq\bar\delta.
\label{eq:commonexpansion}
\end{equation}
Here $\delta_x$ is a point mass. Simultaneous maximum payouts have added probability $p\delta$, offset by no-claim probability to preserve each coordinate mean $p$. This isolates dependence uncertainty. The component is independent of the diagnostic conditional on state and affects every allocation equally at full payout.

Write $R^{E,\bar\delta}_\tau$ and $V_d^{\bar\delta}(\tau)$ for contaminated charges and savings, and $\Omega_{\bar\delta}(\tau;F)$ for their affordable-cost ceiling. Define the tail share and remaining share
\[
\chi_\tau=\frac{p\bar\delta}{\tau},\qquad k_\tau=1-\chi_\tau.
\]

\begin{proposition}[The budget absorbed by common-failure uncertainty]
\label{prop:commonbudget}
For $0<\tau<p$, if $\chi_\tau\geq1$, every allocation has robust charge one and every diagnostic has zero saving. If $\chi_\tau<1$, put
\begin{equation}
\widehat\tau=\frac{\tau-p\bar\delta}{1-\bar\delta}.
\label{eq:effectivetail}
\end{equation}
For static allocation, every finite experiment, and perfect state information,
\begin{equation}
R^{E,\bar\delta}_\tau
=\chi_\tau+k_\tau R^E_{\widehat\tau}.
\label{eq:chargemap}
\end{equation}
In particular, for every design and every positive setup cost,
\begin{equation}
V_d^{\bar\delta}(\tau)=k_\tau V_d(\widehat\tau),\qquad
\Omega_{\bar\delta}(\tau;F)
=k_\tau\Omega(\widehat\tau;F/k_\tau).
\label{eq:budgetmap}
\end{equation}
Under the source assumptions of Proposition~\ref{prop:sourcefunding}, suppose $\chi_\tau\to\chi_0<1$ and $0<F<(1-\chi_0)\overline V$. Then
\begin{equation}
\Omega_{\bar\delta}(\tau;F)\log(1/\tau)
\longrightarrow J_*\{(1-\chi_0)\overline V-F\}.
\label{eq:contaminatedfunding}
\end{equation}
Every maximizing design has $C_{d^*}/\log(1/\tau)\to1/J_*$ and contaminated saving tending to $(1-\chi_0)\overline V$. If instead $F>(1-\chi_0)\overline V$, no design eventually funds the setup cost, even at zero unit cost. Equality has zero scaled ceiling.
\end{proposition}

The common full-loss component occupies the first $p\bar\delta$ units of upper-tail probability. The residual tail is the original distribution at $\widehat\tau$; the added zero-loss mass preserves the mean. Convex order makes $\bar\delta$ the worst contamination level. Appendix~\ref{app:commonproof} proves the identities and limits.

Funding fails before the common loss fills the tail. Let $0<F<\overline V$. The limiting break-even share is
\begin{equation}
\chi_F=1-F/\overline V<1.
\label{eq:ambiguitybudget}
\end{equation}
Above that share, the remaining benefit cannot cover setup before the common event fills the tail. Varying the admitted bound while fixing the physical law isolates ambiguity.

If $\bar\delta=o(\tau)$, the original funding coefficient is recovered. If $p\bar\delta/\tau$ approaches a positive share, the coefficient loses that share of $\overline V$. A fixed positive cap eventually saturates the tail, so the order of limits matters.

\begin{figure}[htbp]
\centering
\includegraphics[width=\textwidth]{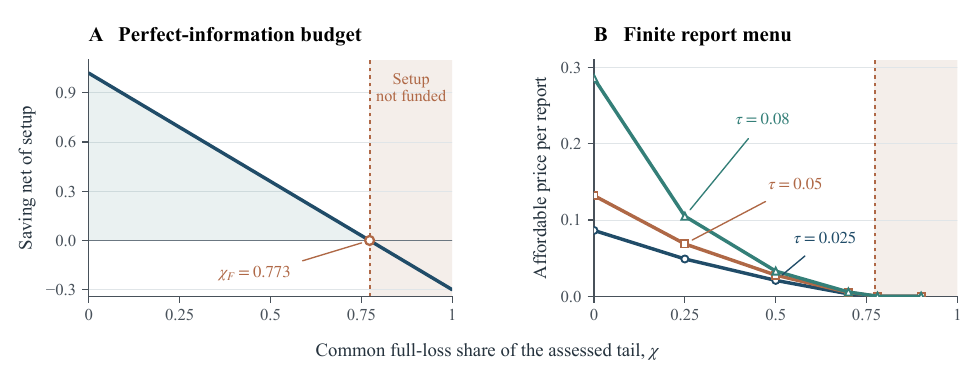}
\caption{Common-failure ambiguity and funding. Inputs: $p=.3$, $M\lambda=10$, $\Delta=.132$, $F=.3$. Panel A gives perfect-information saving less setup; it vanishes at $\chi_F=.77273$, before saturation. Panel B optimizes contingent routing over $1,3,5,9,15$ independent binary reports with error $.2$ and unit cost. Lines join evaluated points. Appendix~\ref{app:numerical} specifies the laws.}
\label{fig:commonbudget}
\end{figure}

\FloatBarrier
\section{When the evidence producer controls acquisition and reports}
\label{sec:hiddenproduction}
Private production must finance acquisition and reporting incentives. Retain the joint loss-law sets and allow any finite payment menu.

There are two states. A risk-neutral producer has fixed positive state probabilities, zero reservation utility and no routing preference. It evaluates payments under fixed laws $\nu_\theta\in\mathcal N_\theta$; the insurer uses every admitted law. A plan chosen before observation costs $\omega C$ and produces a finite raw record with strictly positive laws $P,Q$. Zero-cost plans are uninformative. The producer controls the record and chooses any message in the finite menu. Records remain independent of future losses conditional on state after acquisition deviations. Effort costs enter utility; working capital is unrestricted.

For every positive-cost plan and all sufficiently small $d>0$, a feasible plan costs $\omega(C-d)$, retains the same possible records and satisfies
\begin{equation}
P_d(s)\leq e^{Hd}P(s),\qquad Q_d(s)\leq e^{Hd}Q(s)
\quad\text{for all }s,
\label{eq:localdeterioration}
\end{equation}
for a fixed finite $H$. The constant $H$ limits how fast record probabilities can rise as cost falls. Independent binary tests with error $\tfrac12e^{-\kappa e}$ and cost $\omega\sum_i e_i$ satisfy this condition with $H=\kappa$, uniformly over test count. 

Alternatively, one finite reduction suffices if its probability multiplier is at most $1+Hd$ rather than $e^{Hd}$. This permits deleting an indivisible source from a finite positive-likelihood library. Every positive-cost plan admits one such reduction with the same $H$.

The contract specifies routing and a nonnegative payment $T$. Its complete liability is $Z=Ma\cdot X+T$, priced before acquisition as
\[
\Pi_\tau(Z)=\max_\theta\sup_{\nu\in\mathcal N_\theta}
\{(1-\lambda)\E_{\theta,\nu}Z+\lambda\ES_{1-\tau}^{\theta,\nu}(Z)\},
\qquad 0<\lambda\leq1.
\]
Setup and compensation must satisfy $F+\Pi_\tau(Z)\leq P^0_\tau$, where
$P^0_\tau=M\{p+\lambda(R^0_\tau-p)\}$. Compensation covers effort costs. No joint acquisition and reporting deviation may benefit the producer. Payments may depend on the true state and future loss vector. Acquisition is nonadaptive, with no fines, bonds or outside subsidies. Let $\Omega^{\rm hid}$ be the supremum of funded positive cost coefficients, and zero if none is feasible.

\begin{samepage}
\begin{proposition}[A funding bound for privately produced evidence]
\label{prop:hiddenproduction}
Let $F>0$ and keep the loss-law sets and $H$ fixed. For any funded contract implementing a deterministic acquisition plan, put
$O=\sum_s\min\{P(s),Q(s)\}$, let $\alpha_E$ be the smallest attainable maximum of the two statewise classification errors, and set $B_\tau=P^0_\tau-F-Mp$. Then
\begin{align}
F&\leq M\lambda\{R^0_\tau-R^0_{\min\{\tau/O,1\}}\},\label{eq:hiddenprecision}\\
\omega&\leq H\frac{\alpha_E}{1-\alpha_E}B_\tau.\label{eq:hiddenpayment}
\end{align}
Here $\alpha_E\leq\min\{O,1/2\}$; under reflection $\alpha_E=O/2$. In particular, whenever $\tau<t\leq1$ and
$M\lambda(R^0_\tau-R^0_t)<F$, the affordable cost coefficient satisfies
\begin{equation}
\Omega^{\rm hid}(\tau)\leq
H[B_\tau]_+\min\!\left\{1,\frac{\tau}{t-\tau}\right\}.
\label{eq:hiddenstaticbound}
\end{equation}
Consequently $\Omega^{\rm hid}(\tau)=O(\tau)$. No smaller order bounds every economy in this class: a two-architecture economy with exponential binary accuracy and $\lambda<1$ attains a positive multiple of $\tau$.

If $0<F<\overline V$ and the same technology permits independent repetitions of an informative symmetric source of cost $c>0$ and information $J>0$, enforceable acquisition and record delivery have
\[
\liminf_{\tau\downarrow0}\Omega^{\rm obs}(\tau)\log(1/\tau)
\geq (J/c)(\overline V-F)>0.
\]
Hence $\Omega^{\rm hid}/\Omega^{\rm obs}=O(\tau\log(1/\tau))\to0$ under these shared assumptions.
\end{proposition}
\end{samepage}

The inequalities bound the precision needed to cover setup and its affordable cost. With accurate records, cheaper acquisition changes rewards little. Nonnegative compensation and the insurance budget limit rewards that deter this deviation. The static charge curve $R^0_t$ thus bounds private funding.

Appendix~\ref{app:hiddenproduction} proves the bound and gives an example attaining its order. The joint-loss insurance budget connects information-acquisition incentives to organizational agency costs \citep{carrolleffort,grombmartimort}.
\subsection{When evidence also reduces expected claims}
\label{sec:meanboundary}
Allow unequal marginal means, retaining two states, fixed joint-law sets, bounded payouts and cost-reduction constant $H$. An expected-loss threshold preserves the private-production bound.

Write $m_{\theta\nu}(a)=\E_\nu(a\cdot X)$ and define the static complete quote
\[
P^0_t=M\min_{a\in\Delta_K}\max_\theta\sup_{\nu\in\mathcal N_\theta}
 \{(1-\lambda)m_{\theta\nu}(a)+\lambda\ES^\nu_{1-t}(a\cdot X)\}.
\]
Allow different allocations to determine the mean and the tail. Let
\begin{equation}
Q_t=M\min_{a,b_0,b_1\in\Delta_K}\max_\theta\sup_{\nu\in\mathcal N_\theta}
 \{(1-\lambda)m_{\theta\nu}(b_\theta)+\lambda\ES^\nu_{1-t}(a\cdot X)\}.
\label{eq:meanrelaxation}
\end{equation}
A common allocation $a$ determines the tail; separate allocations $b_\theta$ determine state means, giving a lower bound on the quote. Put $P^0_\infty=\lim_{t\downarrow0}P^0_t$, $Q_\infty=\lim_{t\downarrow0}Q_t$, and
\[
A_\lambda=P^0_\infty-Q_\infty,\qquad
\eta=\sup_{\theta,\nu}\{\max_k\E_\nu X_k-\min_k\E_\nu X_k\},\qquad
\underline\mu=\inf_{\theta,\nu,k}\E_\nu X_k.
\]
The allowance $A_\lambda$ bounds the benefit of choosing the mean allocation separately from the common tail allocation.

\begin{proposition}[A boundary based on expected-loss savings]
\label{prop:meanboundary}
For any funded positive-cost plan, let $O$ and $\alpha_E$ be as in Proposition~\ref{prop:hiddenproduction} and put $\widetilde B_\tau=P^0_\tau-F-M\underline\mu$. Then
\[
\omega\leq H\frac{\alpha_E}{1-\alpha_E}\widetilde B_\tau.
\]
For every $\tau<t\leq1$ with $P^0_\tau-Q_t<F$,
\begin{equation}
\Omega^{\rm hid}(\tau)\leq
H[\widetilde B_\tau]_+\min\!\left\{1,\frac{\tau}{t-\tau}\right\}.
\label{eq:meanfinitebound}
\end{equation}
Moreover,
\begin{equation}
0\leq A_\lambda\leq M(1-\lambda)\eta,
\qquad
F>A_\lambda\ \Longrightarrow\ \Omega^{\rm hid}(\tau)=O(\tau).
\label{eq:meanboundary}
\end{equation}
Thus $F>M(1-\lambda)\eta$ is a sufficient condition. With pure ES pricing ($\lambda=1$), every $F>0$ suffices regardless of marginal means. Equal means across architectures within each admitted law also give $A_\lambda=0$.
\end{proposition}

Shared record mass requires a common tail allocation. Separate state allocations reduce expected claims; if this gain cannot cover setup, the precision and incentive bounds apply. Appendix~\ref{app:meanboundary} gives the proof and a finite-envelope implementation.

\section{Spectral prices and CARA participation}
\label{sec:pricingrobustness}

\paragraph{Smooth tail prices.}
Logarithmically concentrating spectral weights with a matching density bound preserve the inverse-logarithmic procurement rate. Proposition~\ref{prop:spectralfunding} states the conditions and supplies a smooth positive-weight example.

\subsection{A CARA insurer and a bounded allocation benefit}
Take $\lambda=1$ and fixed book $M$. An insurer with utility $-\exp(-\zeta w)$, no other risky exposure and a worst-case criterion over states requires the following premium for unit payout $Y$:
\begin{equation}
\frac1\zeta\log\max_\theta\E_\theta e^{\zeta MY}
=M\max_\theta\frac1\beta\log\E_\theta e^{\beta Y},
\qquad \beta=\zeta M.
\label{eq:carapremium}
\end{equation}
Add fixed setup and evidence costs to this participation premium. 

Use two architectures with loadings $0<\ell<h<1$, reversed across two states. Under allocation $a\in[0,1]$, their portfolio loadings are $g_0(a)=\ell+(h-\ell)a$ and $g_1(a)=h-(h-\ell)a$. The payout in state $\theta$ is
\[
Y_\theta(a)=p+g_\theta(a)(B-p),\qquad B\sim\operatorname{Bernoulli}(p),
\]
independent of the diagnostic. Each allocation has mean $p$. Put
\[
b_-=p+(1-p)\ell,\qquad b_0=p+(1-p)(\ell+h)/2.
\]
These are the endpoints with the state known and with static diversification. Retain the symmetric source library and its cost restrictions, without imposing the tilted-variance bound.

Also allow the common-failure expansion \eqref{eq:commonexpansion}, with cap $\bar\delta_\beta\leq\delta_*<1$. Define
\[
\kappa_\beta=-\beta^{-1}\log\bar\delta_\beta\to\kappa\in[0,\infty],
\qquad
\Delta_\kappa=[b_0-\max\{b_-,1-\kappa\}]_+,
\]
using $\kappa_\beta=\infty$ when the cap is zero. The price is worst-case over both states and admitted contamination levels.

\begin{proposition}[The cost frontier with CARA participation]
\label{prop:carafunding}
If $0<F<M\Delta_\kappa$, the maximum affordable unit cost is positive and attained for sufficiently large $\beta$, and
\begin{equation}
\beta\Omega^{\rm C}_\beta(F)
\longrightarrow\frac{J_*(M\Delta_\kappa-F)}{\Delta_\kappa}.
\label{eq:carafrontier}
\end{equation}
Every maximizing design has $C_{d^*}/\beta\to\Delta_\kappa/J_*$,
saving tending to $M\Delta_\kappa$, and information per cost tending to $J_*$. If $F>M\Delta_\kappa$, no design eventually covers setup cost, even with free testing. At equality with $F>0$, the scaled ceiling is zero.

With no contamination and $0<F<M(b_0-b_-)$, the ceiling is zero for sufficiently small $\beta$, positive for sufficiently large $\beta$, and tends to zero as $\beta\to\infty$. It reaches a positive global maximum at an interior value of risk aversion.
\end{proposition}

The proof gives a uniform approximation over all finite designs. Writing $A_d=\sum_{t\in d}J_t$, the saving differs from
$M\min\{A_d/\beta,\Delta_{\kappa_\beta}\}$ by at most a constant divided by $\beta$. The allocation benefit bounds the budget. Higher risk aversion requires more evidence, lowering the affordable unit cost for a fixed book.

Under a uniform binary prior, the index in \citet[equation (1)]{cabrales2017} reduces to $A_d$ divided by the information price. Our calculation adds a bounded allocation benefit, common loss and the insurance budget.

Without contamination, the required cost grows like $\beta(b_0-b_-)/J_*$, rather than $\log(1/\tau)/J_*$.  Common uncertainty also has a different scale. Any fixed positive cap gives $\kappa=0$ and eventually prevents funding. If $0<F<M(b_0-b_-)$, positive limiting funding slack requires
\[
\kappa>1-b_0+F/M.
\]
The cap must decline exponentially in $\beta$ fast enough to meet this condition. Figure~\ref{fig:pricingrobustness} displays the frontier; Appendix~\ref{app:pricingrobustness} proves both propositions.

\begin{figure}[htbp]
\centering
\includegraphics[width=\textwidth]{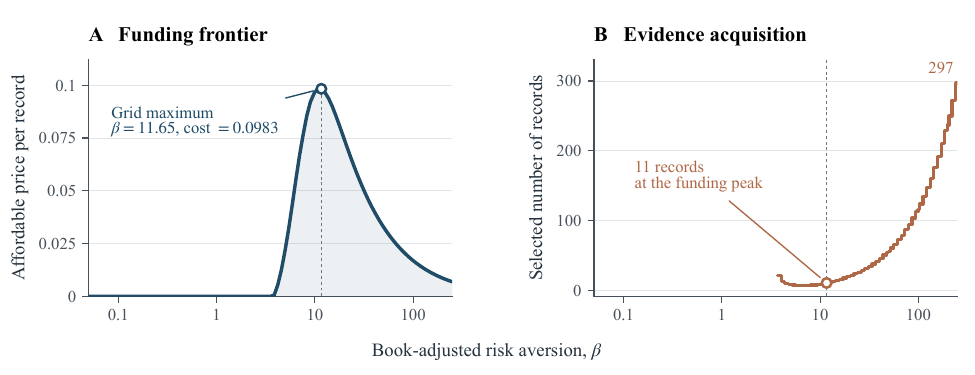}
\caption{CARA procurement frontier. Inputs: $M=10$, $F=.6$, $p=.1$, $\ell=.2$, $h=.8$; independent binary reports have error $.2$ and unit cost. Panel A optimizes over all positive integer counts and count-contingent routing; Panel B gives the selected counts. A perfect-information bound excludes omitted counts. Lines join evaluated values. Appendix~\ref{app:finitecara} gives the calculation.}
\label{fig:finitecara}
\end{figure}
\FloatBarrier
\section{Finite funding and enforceable delivery}
\label{sec:system}
\subsection{A finite test of the financing restriction}
\label{sec:finitetest}
Use the two-state, equal-mean institution of Proposition~\ref{prop:hiddenproduction}, fixing $M$, $p$, $\lambda$, nonnegative compensation and the common cost-reduction bound. Suppose simultaneously
\[
L_t\leq R^0_t\leq U_t,\qquad
0<F_-\leq F\leq F_+,\qquad H\leq H_+.
\]
Define
\[
B_+=M\lambda(U_\tau-p)-F_-,\qquad
\mathcal T=\{t>\tau:M\lambda(U_\tau-L_t)<F_-\}.
\]
On the event that the bounds hold, every qualifying private-production contract satisfies
\begin{equation}
\Omega^{\rm hid}(\tau)\leq U^{\rm hid}:=
H_+[B_+]_+\min\left(\{1\}\cup
 \left\{\frac{\tau}{t-\tau}:t\in\mathcal T\right\}\right).
\label{eq:finitecertificate}
\end{equation}
Use the minimum on a fixed finite grid and the infimum on an unrestricted set. Change $\tau/(t-\tau)$ to $\tau/(2t-\tau)$ under the reflection assumption. An empty $\mathcal T$ leaves the general compensation bound $H_+[B_+]_+$.

A feasible enforceable acquisition and routing plan with cost units $0<C\leq C_+$, contingent premium $P^E_\tau\leq P^E_+$ and baseline premium $P^0_\tau\geq P^0_-$ has affordable unit price at least
\begin{equation}
L^{\rm obs}:=\frac{[P^0_- -P^E_+ -F_+]_+}{C_+}
\leq\Omega^{\rm obs}(\tau).
\label{eq:finiteobservable}
\end{equation}
Enforceable acquisition has a higher funding ceiling throughout these bounds if $L^{\rm obs}>U^{\rm hid}$. Appendix~\ref{app:finitetest} proves the comparison and gives a reproducible finite illustration.

The illustration uses a synthetic book with $M=100$, $p=.1$, reversed loadings $.2$ and $.8$, $\lambda=.6$, and setup cost one. Independent binary tests have error $e^{-e}/2$ at effort $e$ on a $.01$ grid. At $\tau=.01$, a feasible enforceable test supports unit price $3.059$, whereas every private-production contract in the reflected class has unit price at most $1.375$. Under the stated input bounds, these values become $2.915$ and $1.456$. At $\tau=.025$, the same input bounds make the intervals overlap.

\subsection{The affordable delivery fee}
\label{sec:enforceability}
A service enforces acquisition and complete record delivery for a deterministic fee $K\geq0$, holding signal laws, loss laws, coverage and financial opportunities fixed. Add the fee once to setup and acquisition costs.

For any feasible plan in the preceding comparison, define its remaining budget
\begin{equation}
\underline K(\omega)=P^0_- -P^E_+ -F_+-\omega C_+.
\label{eq:enforceabilityfee}
\end{equation}
If $\omega>U^{\rm hid}$ and $0\leq K\leq\underline K(\omega)$, the insurance saving finances this plan and the service, while every private-production contract covered by the upper bound remains infeasible.

\begin{figure}[htbp]
\centering
\includegraphics[width=\textwidth]{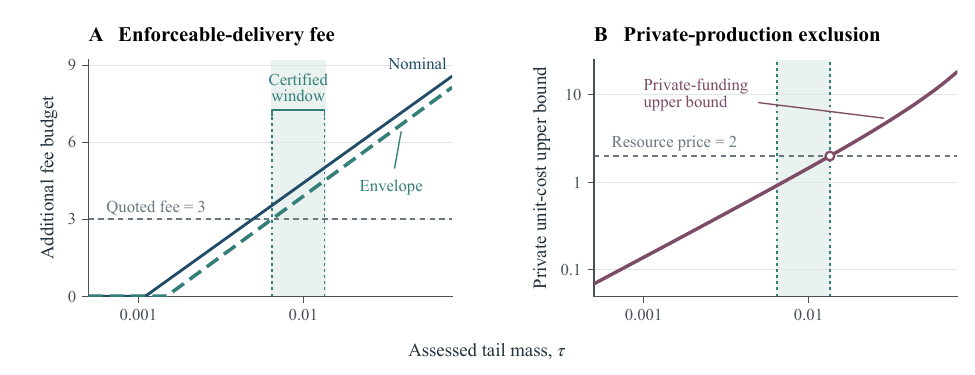}
\caption{A positive cost of enforceable evidence delivery. The fixed resource price is two and the illustrative service fee is three. Shading marks tail masses at which the stated bounds establish both funding for an enforceable plan and exclusion of all qualifying private-production contracts. The fee budget optimizes one-test effort on the stated grid with follow-the-report routing; the private curve is an upper bound. Panel A measures the delivery-fee budget; Panel B measures the private unit-cost bound on a logarithmic vertical scale.}
\label{fig:enforceability}
\end{figure}

In the synthetic economy above, set the actual resource price to $\omega=2$. At $\tau=.01$, a one-test plan supports an additional fee of $4.411$ at the stated inputs and $3.896$ under the stated bounds, while the corresponding hidden-production ceilings are $1.375$ and $1.456$. The robust plan uses effort $4.37$. For a quoted fee of three, both conditions hold throughout
\[
.00644635\leq\tau<.01348203.
\]
The rounded endpoints lie inside the computed interval. Tighter tail assessment lowers both the private ceiling and the delivery budget, bounding the interval in Figure~\ref{fig:enforceability}. Appendix~\ref{app:enforceability} derives the grid calculation and verifies the interval.

\FloatBarrier

\subsection{Measurement and implementation}
Fix coverage, exposure and financial access. Prefund liabilities and count each expense once. Consolidate reinsurance: $(S-T_R)+T_R=S$. Add extra risk-bearing capacity to both budgets.

Link policies, exposure, claims, quotes and acquisition records. Bound $H$ from cheaper feasible plans and their record probabilities. Test incentive responses in controlled economies; identify insured payouts and joint-loss laws in deployment studies. Account for outcome selection \citep{kleinberg} and require bounds selected from data to hold simultaneously.

Commit to the experiment and independently register every attempt, failure and retry. Record sample selection and reuse explicitly \citep{inspectoptions2026,inspectlogs2026}. Charge incremental custody and delivery costs once.

\paragraph{Insurance application.}
Eticas advertises underwriting-dependent discounts up to 20 percent \citep{eticas2026}; a matched credit $dP^0$ leaves a delivery budget of $dP^0-F-\omega C$. AIUC-1 includes remediation \citep{aiuccert2026,aiucfaq2026}. Isolate delivery by fixing the deployed system and payout and itemizing acquisition costs; evaluate remediation separately.

\section{Conclusion}
A bounded allocation benefit yields an inverse-logarithmic procurement ceiling and a linear private-production bound. Common-loss ambiguity reduces funding; shared interpretation errors limit precision. The finite comparison bounds the affordable delivery fee. Application requires matched records of claims, compensation, costs and precision.

\clearpage
\appendix
\section{Proofs for evidence value and source funding}
\label{app:coreproofs}
For a fixed experiment, write $O$ for $O_E$.
\subsection{Uniform convergence over policies and loss-law sets}
For every admitted law, ES of $a\cdot X$ is 1-Lipschitz in $a$ under the $\ell^1$ norm, since $X\in[0,1]^K$. Suprema over arbitrary nonempty $\mathcal N_\theta$ preserve this bound. Let
\[
f_{\theta,\tau}(a)=\sup_{\nu\in\mathcal N_\theta}\ES^\nu_{1-\tau}(a\cdot X).
\]
For each fixed $a$, these functions increase to $L_\theta(a)$ as $\tau\downarrow0$: the supremum over laws commutes with the monotone supremum over tail confidence. The endpoint function is also 1-Lipschitz. On the compact simplex, pointwise convergence of this equi-Lipschitz family to the continuous endpoint is uniform, as follows directly from a finite $\varepsilon$-net. Finite $\Theta$ permits a common uniform bound. Thus $R^0_\tau\to r_\infty(\Theta)$, and the limit can be taken before or after minimization.

Use the compact product of simplices and the norm $\max_s\|a(s)-b(s)\|_1$ for contingent rules. The same Lipschitz argument applies. Conditional independence and finite record space give the endpoint
\[
\sup_{\nu\in\mathcal N_\theta}\max_{s:P_\theta(s)>0}
       \operatorname{ess\,sup}_\nu(a(s)\cdot X)
=\max_{s:P_\theta(s)>0}L_\theta(a(s)).
\]
The supremum over laws commutes with the finite maximum over records. Therefore, the optimized contingent limit is
\[
\min_{\{a(s)\}}\max_s\max_{\theta\in\Theta_s}L_\theta(a(s))
=\max_s\min_{a\in\Delta_K}\max_{\theta\in\Theta_s}L_\theta(a).
\]
The last equality follows because allocations can be chosen separately for each record. Subtracting from the static limit proves \eqref{eq:jointsupport}.

\subsection{Proof of the common-overlap bound}
Set $\mu_s=\min_\theta P_\theta(s)$ and $\gamma=\tau/O\leq1$. For any rule define
$\bar a=O^{-1}\sum_s\mu_sa(s)\in\Delta_K$.
Fix a state and an admitted future law. Choose $\xi(X)$ as a maximizing ES dual density for the loss $\bar a\cdot X$ at tail mass $\gamma$, so $0\leq\xi\leq1/\gamma$ and $\E_\nu\xi=1$. Define
\[
z(s,X)=\frac{\mu_s}{OP_\theta(s)}\xi(X)
\]
when $P_\theta(s)>0$, and zero otherwise. Conditional independence gives $\E_{P_\theta\otimes\nu}z=1$. Moreover $z\leq1/(O\gamma)=1/\tau$. This is a feasible density for the complete joint-payout ES, and
\[
\E[z\,a(S)\cdot X]=\E_\nu[\xi\,\bar a\cdot X]
=\ES^\nu_{1-\gamma}(\bar a\cdot X).
\]
Taking the supremum over laws and maximum over states, then comparing $\bar a$ with the optimal static portfolio, gives $R^E_\tau\geq R^0_{\tau/O}$. Ignoring the experiment gives the reverse upper bound $R^E_\tau\leq R^0_\tau$. The preceding uniform convergence proves the vanishing bound.

\subsection{A uniform perfect-information upper bound}
For finite $\tau$ define the cost of perfect state information as
\[
R^{\rm PI}_\tau=\max_{\theta=1,2}\min_{a\in\Delta_K}f_{\theta,\tau}(a),
\qquad H_\tau=M\lambda(R^0_\tau-R^{\rm PI}_\tau).
\]
The state $\theta$ is revealed; uncertainty within $\mathcal N_\theta$ remains. For any record rule and fixed state, an ES density depending only on $X$ implies
\[
\ES^{P_\theta\otimes\nu}_{1-\tau}(a(S)\cdot X)
\geq\ES^\nu_{1-\tau}((\E_{P_\theta}a(S))\cdot X).
\]
The average portfolio is feasible. Taking the within-state supremum yields the lower bound on cost $R^{\rm PI}_\tau$. Thus $0\leq V_d(\tau)\leq H_\tau$ for every design $d$, and uniform convergence gives $H_\tau\to\overline V=M\lambda\Delta$.

\subsection{A library of evidence sources and a uniform overlap bound}
\label{app:sourceproof}
A type $t$ has a finite space $\mathcal S_t$, an involution $\iota_t$, and strictly positive laws satisfying $Q_t(s)=P_t(\iota_t(s))$. Define
\[
H_t=\sum_s\sqrt{P_t(s)Q_t(s)}=e^{-J_t},\quad
\widetilde P_t(s)=\frac{\sqrt{P_t(s)Q_t(s)}}{H_t},\quad
\ell_t(s)=\log\frac{P_t(s)}{Q_t(s)}.
\]
Reflection makes $\E_{\widetilde P_t}\ell_t=0$. The assumed bound is
$\E_{\widetilde P_t}\ell_t^2\leq vc_t$ uniformly in $t$.
Costs satisfy $c_t\geq c_{\min}>0$, have finite sublevel sets, and $J_*:=\sup_t J_t/c_t\in(0,\infty)$. If $|\ell_t|\leq b$ for all types, the variance bound follows with $v=b^2/c_{\min}$ and $J_t\leq b/2$, so $J_*<\infty$ follows too. In that special case, an informative type and finite cost sublevel sets imply attainment of $J_*$: a positive feasible rate excludes every type above a finite cost.

For a design $d=(t_1,\ldots,t_k)$, let $A_d=\sum_jJ_{t_j}$ and $C_d=\sum_jc_{t_j}$. Under the product tilted law, the likelihood increments are independent, have mean zero, and have total variance at most $vC_d$. Directly factoring the minimum of the two product densities gives
\begin{align}
O_d&=e^{-A_d}\E_{\widetilde P_d}
       \exp\!\left(-\frac12\left|\sum_j\ell_{t_j}\right|\right),\label{eq:sourcetilt}\\
e^{-A_d-\sqrt{vC_d}/2}&\leq O_d\leq e^{-A_d}.
\label{eq:sourceoverlap}
\end{align}
For the lower bound, Jensen's inequality gives $\E e^{-|Z|/2}\geq e^{-\E|Z|/2}$, and Cauchy--Schwarz gives $\E|Z|\leq\sqrt{\E Z^2}$. This calculation is a symmetric version of classical exponential testing bounds. In particular, \citet[Section 2, Lemma 1]{tsitsiklis} gives upper and lower error bounds involving the summed log moment generating function and its second derivative. The bound holds uniformly over the source-cost menu.

\subsection{Proof of the source-design funding theorem}
Write $L=\log(1/\tau)$ and retain the perfect-state-information upper bound $H_\tau=M\lambda(R^0_\tau-R^{\rm PI}_\tau)\to\overline V$ established above. It bounds $V_d$ uniformly over designs because diagnostics remain independent of future losses given the state. Ignoring their records remains feasible.

Fix $\delta\in(0,1)$. If $C_d\leq(1-\delta)L/J_*$, then $A_d\leq J_*C_d$ and
\[
\frac{\tau}{O_d}\leq
\exp\{-\delta L+\tfrac12\sqrt{v(1-\delta)L/J_*}\}\longrightarrow0
\]
uniformly over all such designs. For small $\tau$ this ratio is at most one. The overlap bound of Proposition~\ref{prop:jointoverlap} and convergence of $R^0_t$ to its endpoint therefore imply $\sup_{C_d\leq(1-\delta)L/J_*}V_d(\tau)\to0$. Positive $F$ excludes these designs from funding.

For a lower bound, choose any informative type $t$ and repeat it
$k=\lceil(1+\delta)L/J_t\rceil$ times. Symmetric maximum likelihood, with half weight on either state at a likelihood tie, has the same error weight in both states, equal to $O_d/2\leq e^{-kJ_t}/2$. At a tie use the average of the two state-specific endpoint-minimizing portfolios. Its loss differs in expected absolute value from the correct portfolio by at most the error weight. The ES Lipschitz bound in expected absolute deviation consequently gives
\[
V_d(\tau)\geq M\lambda
 \left[R^0_\tau-r^{\rm PI}_\infty-\frac{e^{-kJ_t}}{2\tau}\right]_+
\longrightarrow\overline V.
\]
Thus $\liminf L\Omega\geq (J_t/c_t)(\overline V-F)/(1+\delta)$. Take types with rates arbitrarily close to $J_*$ and then let $\delta$ decrease to zero. Uniform exclusion and $V_d\leq H_\tau$ give the matching upper bound $J_*(\overline V-F)/(1-\delta)$ before that final limit. This proves \eqref{eq:sourcefunding} without presuming a best type exists.

For sufficiently small $\tau$, a positive objective $b_0$ is feasible. No design costing more than $[H_\tau-F]_+/b_0$ improves it. Since type costs have finite sublevel sets and each source costs at least $c_{\min}$, only finitely many source lists satisfy that cutoff. The objective maximum is attained.

For every maximizing sequence, uniform exclusion implies $\liminf C_{d^*}/L\geq1/J_*$. The inequality $C_{d^*}\Omega\leq H_\tau-F$ gives the reverse limit. The objective identity then gives $V_{d^*}\to\overline V$. If along a subsequence $A_{d^*}\leq(1-\varepsilon)L$ for some $\varepsilon>0$, \eqref{eq:sourceoverlap} and $C_{d^*}=O(L)$ imply $\tau/O_{d^*}\to0$, contradicting that value limit. Hence $\liminf A_{d^*}/L\geq1$; the bound $A_{d^*}\leq J_*C_{d^*}$ supplies the reverse inequality. It follows that $A_{d^*}/C_{d^*}\to J_*$. Finally,
\[
J_*C_d-A_d=\sum_{t\in d}c_t(J_*-J_t/c_t)
\]
bounds $\varepsilon$ times the cost assigned to types at least $\varepsilon$ below the optimal rate. Their cost share vanishes. If $\Delta=0$, $H_\tau\to0$ excludes every design once $H_\tau<F$.

\subsection{Shared source errors: depth, source fees, and a zero-error boundary}
\label{app:depthproof}
Write the states as bits $\vartheta\in\{0,1\}$. A source draws $B\sim\operatorname{Bernoulli}(\eta)$ and returns $R_\ell=\vartheta\oplus B\oplus E_\ell$, where $E_\ell$ are independent Bernoulli$(\epsilon)$ errors. All draws are independent of future losses given $\vartheta$, and source errors are independent across sources. The count of ones is sufficient for the two likelihoods; conditional ordering probabilities are the same in both states. Writing $b_n(k;q)$ for the binomial probability mass function, the count laws are
\[
P_n(k)=(1-\eta)b_n(k;1-\epsilon)+\eta b_n(k;\epsilon),
\qquad Q_n(k)=P_n(n-k).
\]
The information $J_n=-\log\sum_{k=0}^n\sqrt{P_n(k)Q_n(k)}$ therefore equals that of the full ordered record. Costs are $c_n=c_0+c_1n$ with $c_0,c_1>0$. Write $I_\epsilon=-\log[2\sqrt{\epsilon(1-\epsilon)}]$.

\begin{proposition}[Optimal testing depth with a source-level error]
\label{prop:sourcedepth}
For $0<\eta,\epsilon<1/2$, $J_n$ is nondecreasing and converges to $I_\eta=-\log[2\sqrt{\eta(1-\eta)}]$. The rate $J_n/(c_0+c_1n)$ has a nonempty finite set of maximizing depths. The smallest and largest such depths are nondecreasing in $c_0/c_1$. If the maximizer $n^*$ is unique and $0<F<\overline V$, every optimal source design has
\[
\frac{k^*}{\log(1/\tau)}\longrightarrow\frac1{J_{n^*}},\qquad
\frac{\sum_{j=1}^{k^*}n_j}{k^*}\longrightarrow n^*.
\]
For any fixed finite bound on the number of sources, $V_d(\tau)\to0$ uniformly over their depths. If $\eta=0$ and $0<F<\overline V$, every positive maximizing design uses one source, whose depth divided by $\log(1/\tau)$ tends to $1/I_\epsilon$.
\end{proposition}
\begin{proof}
Observing $n+1$ draws dominates observing $n$, so the Hellinger affinity is nonincreasing and $J_n$ is nondecreasing. Revealing $U=\vartheta\oplus B$ dominates every finite record; hence $J_n\leq I_\eta$. A majority estimate of $U$ has symmetric error $e_n\to0$, with random splitting at ties. Its error about $\vartheta$ is $\eta+(1-2\eta)e_n$. By data processing, its information is at most $J_n$ and converges to $I_\eta$. This proves the limit. The elementary data-processing inequality here follows from Cauchy--Schwarz when summing densities over the fibers of a garbling.

The likelihood ratio of the two mixture laws lies in $[\eta/(1-\eta),(1-\eta)/\eta]$, independently of depth. Thus the source library satisfies the uniform variance condition and has bounded $J_n$. Its positive rates tend to zero as $n\to\infty$, giving a finite maximizing set. For $n_2>n_1$, with $J_2\geq J_1>0$, the preference for the deeper source is equivalent to
\[
\frac{J_2}{z+n_2}\geq\frac{J_1}{z+n_1}
\quad\Longleftrightarrow\quad
z(J_2-J_1)\geq J_1n_2-J_2n_1,\qquad z=c_0/c_1.
\]
If $J_2=J_1$, the deeper choice is strictly dominated. Otherwise the inequality switches in favor of depth at most once, proving that both the smallest and largest optimal depths are nondecreasing.

For a unique maximizer, rates tending to zero imply a strictly positive gap to every other type. Proposition~\ref{prop:sourcefunding} assigns $o(L)$ cost to those types. They use $o(L)$ observations because $c_n\geq c_1n$, and $o(L)$ sources because $c_n\geq c_0+c_1$. Cost on the optimal type is $C_{d^*}-o(L)\sim L/J_*$. Dividing by $c_{n^*}$ and using $J_*=J_{n^*}/c_{n^*}$ gives the source-count and average-depth limits.

With at most $K$ sources, every record is a garbling of $K$ independent observations of $U$, padding with unused latent observations if necessary. Their strictly positive overlap $O_K$ is a lower bound on every resulting record overlap. For $\tau\leq O_K$, Proposition~\ref{prop:jointoverlap} bounds all such savings by $M\lambda(R^0_\tau-R^0_{\tau/O_K})\to0$.

If $\eta=0$, $J_n=nI_\epsilon$ and the tilted log likelihood variance is $n[\log((1-\epsilon)/\epsilon)]^2$. Thus the general menu theorem still applies, with $J_*=I_\epsilon/c_1$ a supremum not attained at any finite depth. Partitioning a fixed total number of independent observations among several sources leaves their full joint experiment unchanged and raises cost by additional source fees. Every positive maximum therefore uses one source. The cost limit then implies $n^*/L\to1/I_\epsilon$.
\end{proof}

\section{Common-failure uncertainty and the complete budget}
\label{app:commonproof}
\subsection{An identity for a single payout law}
Let $Z\in[0,1]$ have mean $p$, and let $Z_\delta$ have mixture law
$(1-\delta)\mathcal L(Z)+\delta\{p\delta_1+(1-p)\delta_0\}$.
For $0<\tau<p$ and $p\delta<\tau$, set $k=1-p\delta/\tau$ and
$\widehat\tau=(\tau-p\delta)/(1-\delta)$. Then $0<\widehat\tau<1$ and
\begin{equation}
\ES_{1-\tau}(Z_\delta)=p\delta/\tau+k\ES_{1-\widehat\tau}(Z).
\label{eq:scalarcommon}
\end{equation}
To prove the identity, write the upper-tail integral of the mixture. The added mass $p\delta$ at one can be placed first, including when the base law already has an atom there. The remaining tail mass $\tau-p\delta$ comes from the scaled base law. It does not need the added zero atom, because
$\tau<p\leq1-\delta(1-p)$. Its integral is
$(1-\delta)\widehat\tau\ES_{1-\widehat\tau}(Z)$.
Dividing the sum by $\tau$ gives \eqref{eq:scalarcommon}. The tail average includes fractional atoms at either endpoint. If $p\delta\geq\tau$, the added atom alone gives ES equal to one.

The worst admitted mixture has the largest $\delta$. For any convex function $\phi$, the chord inequality gives
$\E\phi(Z)\leq(1-p)\phi(0)+p\phi(1)$. Therefore, for each threshold $t$, the stop-loss expectation $\E(Z_\delta-t)_+$ is nondecreasing in $\delta$. The infimum representation \eqref{eq:es} makes ES nondecreasing as well: the objective at a larger $\delta$ is pointwise no smaller for every threshold.

\subsection{Optimization over laws, records, and designs}
For a fixed state, admitted base law, and record rule, $Z=a(S)\cdot X$ has mean $p$. Independence of the added component and $S$ makes its law under \eqref{eq:commonexpansion} exactly the scalar mixture above. The worst cap is $\bar\delta$. The constants $\chi_\tau$, $k_\tau$, and $\widehat\tau$ are the same for every rule, state and within-state base law. Thus taking the supremum over laws, maximum over states, and minimum over record rules in \eqref{eq:scalarcommon} proves \eqref{eq:chargemap}. The same calculation applies to a static rule and to a rule that observes the state.

Subtracting the static and contingent charges proves the saving identity. For every design with $k_\tau>0$,
\[
\frac{[V_d^{\bar\delta}(\tau)-F]_+}{C_d}
=k_\tau\frac{[V_d(\widehat\tau)-F/k_\tau]_+}{C_d}.
\]
Maximizing gives \eqref{eq:budgetmap}. This transformation also preserves the set of maximizing designs whenever the maximum is positive.

\subsection{A moving ambiguity cap and the asymptotic ceiling}
Let $\chi_\tau\to\chi_0<1$ and put $k_0=1-\chi_0>0$. Then
$\bar\delta=\chi_\tau\tau/p\to0$,
$\widehat\tau/\tau\to k_0$, and
$\log(1/\widehat\tau)/\log(1/\tau)\to1$.
If $0<F<k_0\overline V$, choose $\varepsilon>0$ so
$F/k_0\pm\varepsilon$ both lie in $(0,\overline V)$. Eventually $F/k_\tau$ lies between these fixed costs. The ceiling is nonincreasing in setup cost. Applying Proposition~\ref{prop:sourcefunding} at the two fixed costs therefore bounds the transformed ceiling from above and below. Letting $\varepsilon\downarrow0$ gives
\[
\Omega_{\bar\delta}(\tau;F)\log(1/\tau)
\longrightarrow k_0J_*(\overline V-F/k_0),
\]
which is \eqref{eq:contaminatedfunding}. Positivity and attainment follow from the fixed-cost comparison and the finite cost-sublevel argument in Appendix~\ref{app:sourceproof}.

Write $H_t=M\lambda(R^0_t-R^{\rm PI}_t)$ for the perfect-state-information bound. It converges to $\overline V$. Uniform overlap exclusion implies that designs costing less than
$(1-\varepsilon)\log(1/\widehat\tau)/J_*$ have unscaled saving tending to zero. Multiplication by bounded $k_\tau$ does not let them pay the positive setup cost. Therefore every maximizing positive design has asymptotic cost at least $\log(1/\tau)/J_*$. The inequality
\[
C_{d^*}\Omega_{\bar\delta}(\tau;F)
\leq k_\tau H_{\widehat\tau}-F
\]
and the positive coefficient already proved give the reverse bound. The objective identity then yields
$V_{d^*}^{\bar\delta}(\tau)\to k_0\overline V$.

If $F>k_0\overline V$, the uniform upper bound $k_\tau H_{\widehat\tau}$ is eventually less than $F$, excluding every design even at zero unit cost. If $F=k_0\overline V>0$, its excess over $F$ tends to zero. On any subsequence with positive funding, the same uniform lower bound on cost units applies. Consequently $\Omega_{\bar\delta}(\tau;F)\log(1/\tau)\to0$. This proves all claims in Proposition~\ref{prop:commonbudget}.

\section{Synthetic laws and figure construction}
\label{app:numerical}
Figure~\ref{fig:commonbudget} uses two states, three architectures, and two admitted laws per state. Each law has probabilities $(.1,.15,.75)$ at three vectors. The first two vectors are
\[
\begin{array}{c|cc}
 &\text{Law 1}&\text{Law 2}\\\hline
\theta=1&(.85,.30,.55),\ (.45,.45,.65)&(.80,.32,.58),\ (.50,.44,.62)\\
\theta=2&(.30,.90,.60),\ (.45,.45,.65)&(.32,.84,.58),\ (.44,.50,.64).
\end{array}
\]
The third vector is $(p\mathbf1-.1v_1-.15v_2)/.75$, where $p=.3$. All coordinates are in $[0,1]$ and have mean $p$. The endpoint of the static portfolio $(.34,.28,.38)$ is $.582$. A convex combination of the first vectors in state 1 law 1, state 2 law 1, and state 1 law 2, with weights $(.24,.46,.30)$, equals $(.582,.582,.582)$, proving the matching lower bound. Knowing state 1 permits architecture 2, and knowing state 2 permits architecture 1, each with endpoint $.45$. The vector $(.45,.45,.65)$ shared by one law in each state proves the state-known lower bound. Hence $\Delta=.132$ exactly.

Every original support vector has probability at least $.1$. Thus the static and state-known charges are equal to their endpoints if $\widehat\tau\leq.1$. At the displayed values $\tau=.025,.05,.08$ and $\chi\in[0,1)$, $\widehat\tau\leq\tau$; Panel A's perfect-information net budget is exactly $(1-\chi)1.32-.3$. Its zero is $\chi_F=17/22$.

For Panel B, a report independently flips the state with probability $.2$. For each of the five allowed sample counts $m$, the count of positive reports is sufficient. We solve the complete joint ES portfolio program over allocations conditional on that count. The plotted ceiling maximizes the resulting net premium saving divided by $m$ over that finite menu.

\section{Private production under general joint loss ambiguity}
\label{app:hiddenproduction}
\subsection{Compensation and a feasible effort reduction}
Fix a contract and the producer's within-state laws. Write $W_\theta(m)\geq0$ by averaging each message's payment over future losses. Conditional independence makes these functions independent of the acquisition plan. Write the producer's state weights as $\pi_0,\pi_1>0$, with sum one. Define
\[
M_\theta=\max_m W_\theta(m),\qquad
W^{\rm PI}=\pi_0M_0+\pi_1M_1,\qquad
W(P,Q)=\sum_s\max_m\{\pi_0P(s)W_0(m)+\pi_1Q(s)W_1(m)\}.
\]
The producer's shortfall from its perfect-information payment is
\[
R_T(P,Q)=W^{\rm PI}-W(P,Q)
=\sum_s\min_m\{\pi_0P(s)[M_0-W_0(m)]+\pi_1Q(s)[M_1-W_1(m)]\}.
\]
Every coefficient in braces is nonnegative. The feasible deterioration in \eqref{eq:localdeterioration} therefore implies
$R_T(P_d,Q_d)\leq e^{Hd}R_T(P,Q)$. Incentive compatibility allows the producer to choose its best report after that deterioration, so
\[
\omega d\leq W(P,Q)-W(P_d,Q_d)
\leq(e^{Hd}-1)R_T(P,Q).
\]
Taking $d\downarrow0$ gives $\omega\leq H R_T(P,Q)$.

For the alternative finite reduction, the same calculation gives $R_T(P_d,Q_d)\leq(1+Hd)R_T(P,Q)$ and directly $\omega\leq H R_T(P,Q)$, without a limit. Consider independent sources with positive laws $P_t,Q_t$ and cost units $c_t>0$. Deleting one source and privately replacing its record by a draw from $(P_t+Q_t)/2$ is a feasible deviation when raw acquisition is unobserved. In either state its record-probability multiplier is at most $(1+L_t)/2$, where $L_t=\max_s\max\{P_t(s)/Q_t(s),Q_t(s)/P_t(s)\}$. Thus $H=\sup_t(L_t-1)/(2c_t)<\infty$ suffices. A finite library satisfies this bound.

A minimax classification rule has error at most $\alpha_E$ in either state. After guessing state $\theta$, the producer can send a message attaining $M_\theta$. Nonnegative payments imply
$W(P,Q)\geq(1-\alpha_E)W^{\rm PI}$ for any producer prior. Thus
\begin{equation}
\omega\leq H R_T(P,Q)
\leq H\frac{\alpha_E}{1-\alpha_E}W(P,Q).
\label{eq:hiddenregretbound}
\end{equation}
A fair coin shows $\alpha_E\leq1/2$. Maximum likelihood, with fair tie breaking, has statewise errors summing to $O$, so each is at most $O$ and $\alpha_E\leq O$. Under reflection those two errors equal $O/2$, which is also the minimum average error under equal state weights; hence $\alpha_E=O/2$. Randomized reporting gives the same bound: a mixture of messages cannot exceed the posterior maximum defining $W$.

For the stated binary example, reducing any positive effort by $d$ multiplies a wrong-bit probability by $e^{\kappa d}$ and decreases a correct-bit probability. Every product-record probability therefore increases by at most that factor in either state. This verifies \eqref{eq:localdeterioration} for any number of other tests. More generally, a finite exponential family $P_e(s)\propto r_s e^{e h_s}$ paired with $Q_e(s)\propto r_s e^{-e h_s}$ has $P_0=Q_0$ and satisfies the condition with $H=2\max_s|h_s|$, even for asymmetric positive weights $r$.

\subsection{The complete liability bounds both precision and compensation}
Every routing rule has mean physical payout $Mp$ in every admitted state and law. Expected shortfall is at least the mean. Evaluating the funded contract under the producer's admitted law in each state yields
\[
Mp+\E_\theta T\leq\Pi_\tau(Z)\leq P^0_\tau-F.
\]
Taking their $\pi$-weighted average bounds $W(P,Q)\leq B_\tau$. Combining with \eqref{eq:hiddenregretbound} proves \eqref{eq:hiddenpayment}, including $\lambda=1$. If $B_\tau<0$, funding is impossible.

Nonnegative transfers cannot lower the physical claim's risk price. Giving the association the full raw record relaxes the implemented allocation problem. If reporting randomizes, averaging the allocation conditional on the raw record lowers ES by conditional independence and convexity. For $O\geq\tau$, Proposition~\ref{prop:jointoverlap} gives
$\Pi_\tau(Z)\geq Mp+M\lambda(R^0_{\tau/O}-p)$.
For $O<\tau$, the same statement with $R^0_1=p$ follows from the mean bound. Subtraction from the static quote proves \eqref{eq:hiddenprecision}.

Suppose $M\lambda(R^0_\tau-R^0_t)<F$ with $t>\tau$. If $O\geq\tau/t$, then $\tau/O\leq t$ and the monotonicity of the static ES charge implies
$R^0_{\tau/O}\geq R^0_t$, contradicting \eqref{eq:hiddenprecision}. Hence $O<\tau/t$. Since $\alpha_E\leq\min\{O,1/2\}$ and $x/(1-x)$ is increasing, substitution in \eqref{eq:hiddenpayment} proves \eqref{eq:hiddenstaticbound}. Under reflection the sharper finite bound is $H[B_\tau]_+\tau/(2t-\tau)$.

Let $r_\infty=r_\infty(\{0,1\})$. The previously proved uniform endpoint convergence gives a fixed $t_0>0$ such that
$M\lambda(r_\infty-R^0_{t_0})<F$. Since $R^0_\tau\leq r_\infty$, this same $t_0$ qualifies for every $0<\tau<t_0$. Moreover $B_\tau\leq M\lambda(r_\infty-p)$. Equation~\eqref{eq:hiddenstaticbound} now gives the asserted linear upper rate uniformly over contracts, finite report menus, and implemented plans satisfying the same $H$.

For the enforceable comparison, repeat the stipulated source
$k=\lceil(1+\eta)\log(1/\tau)/J\rceil$ times. Symmetric maximum likelihood has statewise error at most $e^{-kJ}/2$. Route using statewise endpoint-minimizing portfolios. The ES Lipschitz bound makes the loss of gross saving at most $M\lambda e^{-kJ}/(2\tau)\to0$. Its cost units are $kc$. Consequently the affordable coefficient times $\log(1/\tau)$ has liminf at least $(J/c)(\overline V-F)/(1+\eta)$. Letting $\eta\downarrow0$ proves the claim.

\subsection{Why the linear order is sharp for the stated class}
Use two reversed loadings $0<\ell<h<1$ and payout $p+g(B-p)$, with $B\sim\mathrm{Bernoulli}(p)$ independent of evidence. Take a uniform producer prior, $0<\lambda<1$, exponential error $\varepsilon(e)=\tfrac12e^{-\kappa e}$, and set
\[
V_*=\frac{\lambda M(1-p)(h-\ell)}2,\qquad
0<F<V_*,\quad A=V_*-F,\quad a=\frac{A}{4pV_*},\quad
b=\frac{A}{4(1-\lambda)(1-p)}\leq M\ell.
\]
The last inequality leaves room for the bonus below the high claim. At tail mass $0<\tau<p$, choose
\[
\varepsilon=a\tau,\qquad e=-\kappa^{-1}\log(2a\tau),\qquad
\omega=\frac{\kappa A^2}{16pV_*(1-\lambda)}\tau.
\]
Follow the producer's recommendation and pay $b$ precisely when the normalized claim is $p(1-\ell)$. The four claim outcomes are distinct. That event verifies a correct recommendation on the $B=0$ branch. At any effort $e'$, the best binary report has expected reward $(1-p)b[1-\varepsilon(e')]$. Its utility is strictly concave in effort and has its unique maximum at $e$, because $\omega=\kappa\varepsilon(1-p)b$. Truthful reporting is strict at positive effort; constant or inverted reporting cannot improve on a correct posterior guess. Utility exceeds the zero-effort payment $(1-p)b/2>0$, giving participation.

The construction also allows any finite nonadaptive panel. At total effort $C$, every bit record has each state probability at least the product of its error probabilities, so raw overlap is at least
$2^n\prod_i\varepsilon(e_i)=e^{-\kappa C}$. Its best correctness probability is therefore no greater than that of the single test at effort $C$. The same one-test optimum withstands arbitrary finite panel and reporting deviations at equal total resource cost.

The bonus is below the gap $M\ell$ between the correct low claim and the smallest high claim. Adding it leaves the upper claim branch, whose probability is $p>\tau$, unchanged. Direct tail integration gives gross saving
$V_*[1-2p\varepsilon/\tau]=V_*-A/2$.
After setup the available saving is $A/2$. The premium increase from compensation is
$(1-\lambda)(1-p)b(1-\varepsilon)=A(1-\varepsilon)/4<A/4$.
Thus funding has positive slack and $\omega$ is a positive constant times $\tau$. This example attains the order of the general upper bound.

\subsection{Independent finite checks and their scope}
The audit checks 100 arbitrary nonnegative payment menus and 300 local deteriorations for nonbinary exponential-family records, including asymmetric experiments and producer priors. It also solves 36 complete-liability linear programs with general joint loss laws, fractional allocations, and state/support-contingent transfers. These impose reporting incentives, necessary effort conditions, participation, and no-effort deviations. They bound globally incentive-compatible outcomes from above. Static ES programs independently evaluate the finite bound. A separate audit checks the explicit construction's full loss-plus-payment distribution and deviations to finite independent panels.

\section{Expected-loss savings and the production boundary}
\label{app:meanboundary}
\subsection{A quote relaxation from common record mass}
Fix a finite raw record with $O>0$. Define $w(s)=\min\{P(s),Q(s)\}/O$, and let $a(s)$ be the allocation after that record. Randomized reporting may first be replaced by its average allocation: conditional independence and convexity weakly lower the price of claims. Put
\[
\bar a=\sum_s w(s)a(s),\qquad
b_\theta=\sum_s P_\theta(s)a(s).
\]
For each admitted law, the expected physical payout is exactly $M m_{\theta\nu}(b_\theta)$. If $O\geq\tau$, the common-mass dual-density argument in Proposition~\ref{prop:jointoverlap} gives
\[
\ES^{P_\theta\otimes\nu}_{1-\tau}(a(S)\cdot X)
\geq \ES^\nu_{1-\tau/O}(\bar a\cdot X).
\]
To see this directly, take any ES density $z(X)$ at tail mass $\tau/O$. The joint density $O w(s)z(X)/P_\theta(s)$ integrates to one and is bounded by $1/\tau$. Its expectation of $a(S)\cdot X$ is the expectation of $\bar a\cdot X$ under $z$. Maximizing over $z$ proves the inequality, including atoms. The same $\bar a$ and pair $(b_0,b_1)$ work across all within-state laws because record laws do not depend on $\nu$.

Nonnegative compensation cannot lower the price of claims. Maximizing over the admitted state and law and then relaxing $(\bar a,b_0,b_1)$ to all triples yields
\begin{equation}
\Pi_\tau(Ma(S)\cdot X+T)\geq Q_{\tau/O},\qquad O\geq\tau.
\label{eq:meanquotelower}
\end{equation}
Now suppose $t>\tau$ and $P^0_\tau-Q_t<F$. If $O\geq\tau/t$, then $O\geq\tau$ and $\tau/O\leq t$. Monotonicity of $Q_t$ would give $\Pi_\tau\geq Q_{\tau/O}\geq Q_t$, contradicting the complete funding condition. Therefore $O<\tau/t$.

\subsection{Compensation and the uniform limit}
Under the producer's admitted law in each state, every allocation has expected physical payout at least $M\underline\mu$. Since mean--ES prices dominate the mean,
\[
M\underline\mu+\E_\theta T\leq\Pi_\tau(Ma\cdot X+T)\leq P^0_\tau-F.
\]
Averaging with the producer's prior bounds its expected compensation by $\widetilde B_\tau$. The compensation-shortfall argument in Appendix~\ref{app:hiddenproduction} does not use equal marginal means: conditional independence still gives fixed statewise expected payments for every message. It therefore gives $\omega\leq H\alpha_E\widetilde B_\tau/(1-\alpha_E)$. Combining this with $\alpha_E\leq\min\{O,1/2\}$ and $O<\tau/t$ proves \eqref{eq:meanfinitebound}. Under reflection its sharper factor is $\tau/(2t-\tau)$. A negative compensation budget cannot finance a positive-cost plan.

For every $t$, the restriction $b_0=b_1=a$ in \eqref{eq:meanrelaxation} gives $Q_t\leq P^0_t$. Conversely, for every feasible triple and every law,
\[
m_{\theta\nu}(b_\theta)\geq m_{\theta\nu}(a)-\eta.
\]
Thus $Q_t\geq P^0_t-M(1-\lambda)\eta$. The functions inside the robust maximizations are uniformly Lipschitz in their simplex arguments because $X\in[0,1]^K$. ES rises to the essential supremum as $t\downarrow0$. The maxima over laws commute with this increasing limit; a finite covering of the compact simplex product makes convergence uniform. Consequently both minimized quotes converge, and their limits equal the programs obtained by replacing ES by the within-law essential supremum. This proves the bounds on $A_\lambda$.

If $F>A_\lambda$, choose a fixed $t_0>0$ so that
$Q_{t_0}>Q_\infty-(F-A_\lambda)/2$. For all $\tau<t_0$,
\[
P^0_\tau-Q_{t_0}\leq P^0_\infty-Q_{t_0}
<A_\lambda+(F-A_\lambda)/2<F.
\]
The same cutoff therefore qualifies uniformly, and $\widetilde B_\tau\leq M-F-M\underline\mu$ is bounded. Equation~\eqref{eq:meanfinitebound} gives $O(\tau)$. When $\lambda=1$, the variables $b_0,b_1$ disappear and $Q_t=P^0_t$. When every architecture has the same mean within each admitted law, these variables likewise do not change the objective. These arguments prove both special cases; means can differ across states or laws.

\subsection{Financing evidence through expected-loss savings}
In each state, a common event with ambiguous probability $q\in[q_-,q_+]$, $0<q_-<q_+<1$, makes both architectures pay one. Otherwise their payouts are $\ell<h<1$, with the safer architecture reversed across states. Let $\lambda<1$. A binary test has error $\varepsilon(e)=\tfrac12e^{-\kappa e}$; a producer with a uniform prior evaluates payments at $q_+$. Follow its recommendation and pay a bonus $b>0$ exactly when the realized claim equals $M\ell$. Require $b\leq M(1-\ell)$ so this bonus does not exceed the catastrophic payment.

For any target $\varepsilon\in(0,1/2)$, set $e=-\log(2\varepsilon)/\kappa$ and $\omega=\kappa(1-q_+)b\varepsilon$. This effort and truthful reporting are optimal against every finite independent nonadaptive panel and every reporting deviation. For all $0<\tau\leq q_-$, the contract is funded whenever
\begin{equation}
(1-\lambda)(1-q_+)
\{M(h-\ell)(1/2-\varepsilon)-b(1-\varepsilon)\}\geq F.
\label{eq:meanfundedcountercase}
\end{equation}
The catastrophic tail is unchanged. Expected claims fall, and part of that saving pays the incentive bonus. Hence a strictly positive, fixed $\omega$ can remain affordable as $\tau\downarrow0$.

The effort price for the synthetic inputs $M=100$, $\lambda=.6$, $F=1$, $[q_-,q_+]=[.01,.02]$, $(\ell,h)=(.1,.4)$, $\kappa=1$, $\varepsilon=.1$, and $b=2$ is $.196$ and $A_\lambda=5.88>F$. The static quote is $70.6$; claims plus compensation and setup cost $67.6016$. The saving of $2.9984$ is unchanged at every $\tau\leq.01$. Raising the tail weight instead reduces this ordinary-loss budget. At $\lambda=.95$, even perfect state knowledge saves at most $.735<F$ in this economy. Reducing $\tau$ and increasing $\lambda$ therefore have different economic effects.

\subsection{Global incentives in the countercase}
The common catastrophe is independent of the record, conditional on the state, under every $q\in[q_-,q_+]$. Claim values $M\ell$, $Mh$, and $M$ are distinct. The bonus on $M\ell$ therefore rewards precisely a correct recommendation outside catastrophe. A single test at effort $x$ gives maximum expected compensation
\[
W(x)=(1-q_+)b(1-\tfrac12e^{-\kappa x}).
\]
Its derivative at the target $e$ equals $\omega$ and its second derivative is strictly negative. Hence $W(x)-\omega x$ has the unique maximum $e$ among all single-test efforts. At positive effort, choosing the more likely state is strictly optimal. The optimized utility is at least the zero-effort utility $(1-q_+)b/2>0$, so participation holds.

For any independent panel of $n$ binary tests with total effort $C$, each state probability of every record is at least the product of its bit error probabilities. Therefore
\[
O\geq2^n\prod_{i=1}^n(\tfrac12e^{-\kappa e_i})=e^{-\kappa C}.
\]
Under the uniform prior the greatest probability of a correct recommendation is $1-O/2$. It is no greater than $1-\tfrac12e^{-\kappa C}$, which a single test with effort $C$ attains. Compensation for any reporting rule is therefore bounded by $W(C)$. The one-test maximum is globally optimal against all finite independent nonadaptive panels, including plans with zero-effort tests and the zero-cost uninformative plan. Randomizing among such plans cannot do better than their maximum. Reducing any positive bit effort verifies the same regular cost-reduction condition with $H=\kappa$.

The condition $M\ell+b\leq M$ bounds every complete payout by $M$. The catastrophic event already pays $M$ with probability at least $q_-$. Thus ES equals $M$ for all $\tau\leq q_-$, both with and without evidence. Complete expected payout conditional on noncatastrophe is
$M[\ell+(h-\ell)\varepsilon]+b(1-\varepsilon)\leq M$.
The worst admitted mean is consequently attained at $q_+$. The complete quote is exactly
\[
M\lambda+(1-\lambda)
\{M[q_++(1-q_+)(\ell+(h-\ell)\varepsilon)]
 +(1-q_+)b(1-\varepsilon)\}.
\]
The optimal static allocation splits equally across the reversed architectures and costs
$M\{\lambda+(1-\lambda)[q_++(1-q_+)(\ell+h)/2]\}$.
Subtracting compensation and setup gives \eqref{eq:meanfundedcountercase}. In this economy the relaxed tail is always one while each state-specific mean is minimized at its safer architecture, giving
\[
A_\lambda=M(1-\lambda)(1-q_+)(h-\ell)/2.
\]
Perfect knowledge also achieves this gross saving, so it is an upper bound on all claim-price savings at these tails. Even with free and perfectly informative evidence, no nonnegative-payment contract can cover setup when $A_\lambda<F$.

\subsection{Measurement and finite verification}
The finite certificate in Appendix~\ref{app:finitetest} uses equal marginal means. With unequal means, replace its static-gap condition by $U_{P^0}-L_{Q_t}<F_-$ and its compensation cap by
$B_+=U_{P^0}-F_--M\underline\mu_-$, where $P^0_\tau\leq U_{P^0}$, $Q_t\geq L_{Q_t}$, and $\underline\mu\geq\underline\mu_-$ hold jointly. Every qualifying $t>\tau$ gives the ceiling $H_+[B_+]_+\min\{1,\tau/(t-\tau)\}$. A finite grid permits taking their minimum. An enforceable-plan lower bound is unchanged. The envelopes require linked mean and tail evidence and simultaneous coverage under the admitted models.

The synthetic checks use independently formulated allocation and ES programs. Seventy-two unequal-mean economies test the overlap relaxation, its endpoint allowance, and the pure-ES reduction; sixteen additional cases test architecture-equal means that differ across states and laws. Forty-nine constructed economies check complete-liability tail invariance, one-test optimization, and finite-panel deviations.

\section{Pricing criteria and evidence finance}
\label{app:pricingrobustness}
\subsection{Smooth spectral tail prices}
A standard spectral price averages expected shortfalls \citep{acerbi}. Let $\mu_\tau$ be a probability measure on $(0,1]$ and define, for each admitted law $P$,
\[
\mathcal S_\tau^P(Z)=\int_{(0,1]}\ES_{1-u}^P(Z)\,\mu_\tau(du),
\qquad B_\tau=\int_{(0,1]}u^{-1}\mu_\tau(du).
\]
At all confidence levels, the same law $P$ applies. In the static and contingent allocation problems, replace ES by $\mathcal S_\tau$ before taking the supremum over laws. Let $V_d^{\mathcal S}$ be the resulting saving and $\Omega^{\mathcal S}$ be the resulting unit-cost ceiling. Keep the source assumptions of Proposition~\ref{prop:sourcefunding} and require
\begin{equation}
B_\tau<\infty,\quad
\frac{\log B_\tau}{\log(1/\tau)}\to1,\qquad
\mu_\tau\bigl((0,\tau^{1-\varepsilon}]\bigr)\to1
\quad\text{for every }\varepsilon\in(0,1).
\label{eq:spectralconditions}
\end{equation}
The last condition concentrates price weight near the tail on a logarithmic scale. The density bound prevents much finer probabilities from dominating.

\begin{proposition}[Funding under a class of spectral prices]
\label{prop:spectralfunding}
If $0<F<\overline V$, then
\[
\Omega^{\mathcal S}(\tau;F)\log(1/\tau)\to J_*(\overline V-F).
\]
Every maximizing design has $C_{d^*}/\log(1/\tau)\to1/J_*$,
$V_{d^*}^{\mathcal S}(\tau)\to\overline V$, and
$\sum_{t\in d^*}J_t/C_{d^*}\to J_*$. A maximum is positive and attained for sufficiently small $\tau$. If $\Delta=0$, a positive setup cost eventually rules out every design.
\end{proposition}

For example, consider the smooth, strictly positive quantile weights
\[
\mathcal S_\tau^P(Z)=\int_0^1
 F_Z^{-1}(1-u)\frac{e^{-u/\tau}}{\tau(1-e^{-1/\tau})}\,du.
\]
Every quantile receives positive weight, with no confidence cutoff. Its ES mixture satisfies \eqref{eq:spectralconditions}, as shown in Appendix~\ref{app:pricingrobustness}. Thus the inverse-logarithmic funding rate does not require a sharp cutoff.

\subsection{Spectral prices: uniform exclusion and attainment}
An ES mixture is coherent by the standard convex-mixture argument \citep{acerbi}. For bounded coupled payouts $U,V$,
\[
|\mathcal S_\tau(U)-\mathcal S_\tau(V)|\leq B_\tau\E|U-V|.
\]
It is also 1-Lipschitz in the uniform norm. The concentration condition in \eqref{eq:spectralconditions} implies that $\mathcal S_\tau^\nu(a\cdot X)$, after the supremum over admitted laws, converges to $L_\theta(a)$ uniformly on the allocation simplex. Indeed, for $v_\tau=\tau^{1-\varepsilon}$ and $q_\tau=\mu_\tau((0,v_\tau])$, nonnegative payouts give
\[
q_\tau\ES^\nu_{1-v_\tau}(a\cdot X)
\leq\mathcal S_\tau^\nu(a\cdot X)\leq L_\theta(a).
\]
Here $q_\tau\to1$; the ES convergence already proved is uniform. This proves convergence of static and state-known charges. Averaging a contingent rule conditional on state lowers every ES component, as in Appendix~\ref{app:coreproofs}; integration preserves the inequality. Thus the perfect-state-information saving $H_\tau^{\mathcal S}\to\overline V$ bounds every design uniformly.

Write $L=\log(1/\tau)$. If $C_d\leq(1-\eta)L/J_*$, the source-overlap bound gives
$O_d\geq\exp\{-(1-\eta)L-O(\sqrt L)\}$ uniformly. Choose
$v_\tau=\tau^{1-\eta/2}$, so $v_\tau/O_d\to0$. For any rule, spectral charge is at least $q_\tau$ times its ES charge at tail mass $v_\tau$. Applying the common-overlap proof to that ES charge gives
\[
R^{d,\mathcal S}_\tau\geq q_\tau R^{0,\rm ES}_{v_\tau/O_d}
\longrightarrow r_\infty(\Theta)
\]
uniformly over such designs. Their saving tends to zero, and they cannot cover $F>0$.

Conversely, repeat an informative type $t$ a total of
$k=\lceil(1+\eta)L/J_t\rceil$ times. Symmetric maximum likelihood, splitting a likelihood tie by averaging portfolios, has statewise error at most $e^{-kJ_t}/2$. The first inequality in this proof bounds its spectral pricing error by $B_\tau e^{-kJ_t}/2\to0$, since $\log B_\tau/L\to1$. The saving tends to $\overline V$. Types with rates approaching $J_*$ give the matching funding coefficient.

The perfect-information bound and finite cost sublevel sets give attainment exactly as in Appendix~\ref{app:sourceproof}. Uniform exclusion yields the lower cost limit; $C_{d^*}\Omega^{\mathcal S}\leq H_\tau^{\mathcal S}-F$ gives the upper limit and the saving limit. If $A_{d^*}\leq(1-\eta)L$ along a subsequence, while $C_{d^*}=O(L)$, the same overlap argument would make its saving vanish. Hence $A_{d^*}/L\to1$, proving the information-per-cost limit. A zero endpoint benefit gives $H_\tau^{\mathcal S}\to0$ and prevents funding. This proves Proposition~\ref{prop:spectralfunding}.

For the smooth example the mixing measure has density
\[
\mu_\tau(du)=\frac{u e^{-u/\tau}}{\tau^2(1-e^{-1/\tau})}\,du
\quad(0<u<1)
\]
and an atom of mass $e^{-1/\tau}/[\tau(1-e^{-1/\tau})]$ at one. Its total mass is one and $B_\tau=1/[\tau(1-e^{-1/\tau})]$. For $v\in(0,1)$,
\[
\mu_\tau((v,1])=
\frac{(1+v/\tau)e^{-v/\tau}-e^{-1/\tau}}{1-e^{-1/\tau}}.
\]
Substituting $v=\tau^{1-\varepsilon}$ verifies concentration. Integrating the ES quantile representation in the opposite order gives the stated smooth weight. No confidence cutoff is used.

\subsection{CARA: a design-uniform bound}
Let $D=h-\ell$, $\Delta=b_0-b_->0$, and let a complete design have record laws $P,Q$ with affinity $e^{-A}=\sum_s\sqrt{P_sQ_s}$. The product reflection swaps $P,Q$. Static allocation is an equal split: the exponential moment
\[
f_\beta(g)=p e^{\beta[p+(1-p)g]}+(1-p)e^{\beta p(1-g)}
\]
is increasing in $g>0$, and the two state loadings average $(h+\ell)/2$. Thus the static entropic charge $r^0_\beta$ lies between $b_0+\log p/\beta$ and $b_0$.

For every contingent rule, the maximum of its two state moments is at least their average. On $B=1$, arithmetic-geometric mean gives, record by record,
\[
\tfrac12\{P_s e^{\beta(b_-+2\Delta a_s)}
       +Q_s e^{\beta(b_-+2\Delta(1-a_s))}\}
\geq e^{\beta b_0}\sqrt{P_sQ_s}.
\]
Each state moment is also at least $p e^{\beta b_-}$. Consequently the optimized contingent charge is bounded below by
$m_A+\log p/\beta$, where $m_A=\max\{b_-,b_0-A/\beta\}$.

For an upper bound use the feasible allocation
\[
a_s=\left[\frac12+\frac{\log(Q_s/P_s)}{4\beta\Delta}\right]_{[0,1]},
\]
where brackets mean truncation to $[0,1]$. The reflection makes both complete state moments equal. This rule minimizes the sum of the two $B=1$ terms in each record. Their sum is at most
$2e^{\beta b_0}\sqrt{P_sQ_s}+e^{\beta b_-}(P_s+Q_s)$: the first term is the unconstrained minimum, and the added term covers either constrained endpoint. Summing and dividing by two bounds the conditional high-loss moment by $e^{\beta b_0-A}+e^{\beta b_-}$. The low-loss contribution is at most $(1-p)e^{\beta p}\leq(1-p)e^{\beta b_-}$. Therefore the full state moment is at most
$p e^{\beta b_0-A}+e^{\beta b_-}\leq(1+p)e^{\beta m_A}$, and
\begin{equation}
m_A+\frac{\log p}{\beta}
\leq r^d_\beta
\leq m_A+\frac{\log(1+p)}{\beta}.
\label{eq:carariskbound}
\end{equation}
Constants in \eqref{eq:carariskbound} are independent of the number and types of sources.

The uniform binary prior in \citet[equation (1)]{cabrales2017} gives posterior $(P_s,Q_s)/(P_s+Q_s)$ and record probability $(P_s+Q_s)/2$. Its exponentiated relative-entropy expression sums to $\sum_s\sqrt{P_sQ_s}$. Thus $A$ is the numerator of that index. The proof adds the bound on the allocation benefit in this insurance economy.

\subsection{Common-failure uncertainty under CARA}
The worst contamination level is again the cap: the endpoint Bernoulli loss dominates every mean-$p$ payout in convex order. For any optimized static or contingent base entropic charge $r$, contamination transforms it exactly to
\begin{equation}
\Phi_{\beta,\delta}(r)=\frac1\beta
\log\{(1-\delta)e^{\beta r}+\delta[p e^\beta+1-p]\}.
\label{eq:caracontamination}
\end{equation}
The transformation is increasing, so it commutes with the within-state supremum, maximum over states, and minimization over rules. If $\delta=0$ it is the identity. Otherwise write $z_\beta=1+\log\delta/\beta=1-\kappa_\beta$.

Use \eqref{eq:carariskbound}, the static bounds, and $1-\delta\geq1-\delta_*$. The contaminated static charge lies between
$\max\{b_0,z_\beta\}+\log[p(1-\delta_*)]/\beta$
and $\max\{b_0,z_\beta\}+\log2/\beta$.
The corresponding contingent bounds replace $b_0$ by $m_A$, and the upper constant by $\log[2(1+p)]/\beta$. Hence, for
\[
K=M\log\frac{2(1+p)}{p(1-\delta_*)},
\]
the complete premium saving obeys the uniform bound
\begin{equation}
\left|V^{\rm C}_d(\beta)
-M\min\{A_d/\beta,\Delta_{\kappa_\beta}\}\right|
\leq K/\beta.
\label{eq:carasavingbound}
\end{equation}
Indeed, $\max\{b_0,z\}-\max\{b_-,b_0-A/\beta,z\}$ equals
$\min\{A/\beta,[b_0-\max\{b_-,z\}]_+\}$. The same bounds remain valid for zero contamination by taking $z=-\infty$.

\subsection{Optimizing the complete evidence budget}
Let $\Delta_\beta=\Delta_{\kappa_\beta}\to\Delta_\kappa$.
Since $A_d\leq J_*C_d$, \eqref{eq:carasavingbound} gives, writing $x=C_d/\beta$,
\[
\beta\frac{[V_d^{\rm C}-F]_+}{C_d}
\leq\frac{[M\min\{J_*x,\Delta_\beta\}-F+K/\beta]_+}{x}.
\]
For $F>K/\beta$ and positive funding slack, the right side is uniquely maximized at $x=\Delta_\beta/J_*$. Its value is
$J_*(M\Delta_\beta-F+K/\beta)/\Delta_\beta$.
For a lower construction repeat any informative type $t$ approximately $\beta\Delta_\kappa/J_t$ times. Its total information divided by $\beta$ tends to $\Delta_\kappa$; \eqref{eq:carasavingbound} makes its saving tend to $M\Delta_\kappa$. Taking types with rates tending to $J_*$ proves \eqref{eq:carafrontier}. A positive feasible value and finite cost sublevel sets ensure that a maximum is attained.

For any maximizing sequence, a positive numerator requires
$C_d/\beta\geq(F-K/\beta)/(MJ_*)$. The positive limiting ceiling and a uniform upper bound on savings also bound this ratio above. On the resulting compact interval, the limiting bound has a unique maximum at $\Delta_\kappa/J_*$, proving the cost limit. The objective identity gives the saving limit, which in \eqref{eq:carasavingbound} forces $A_d/\beta\to\Delta_\kappa$ and then $A_d/C_d\to J_*$. If $F>M\Delta_\kappa$, the uniform upper bound on saving is eventually below $F$. At equality with $F>0$, any positive-budget sequence still needs cost of order $\beta$, while the maximal net saving tends to zero. Its scaled ceiling therefore tends to zero.

With no contamination, perfect state information bounds all savings by
$M\beta^{-1}\log[f_\beta((h+\ell)/2)/f_\beta(\ell)]$, which tends to zero as $\beta\downarrow0$. A positive setup cost thus excludes testing near zero risk aversion. For large $\beta$, the theorem gives positive funding with a ceiling tending to zero. Each finite design's optimized saving is continuous in $\beta>0$ by compactness of its allocation set. Designs with $C_d>T$ have objective at most $M/T$, uniformly in $\beta$; only finitely many source lists cost at most $T$. The ceiling is therefore a uniform limit of continuous finite maxima and is continuous. A positive interior value, together with the two endpoint limits, gives a positive global interior maximum. This completes Proposition~\ref{prop:carafunding}.

\subsection{Verification and figure construction}
The spectral audit solves 60 full mixture-price allocation programs and 60 ES or endpoint comparison programs in 30 random joint-law economies. Independent evaluation of each optimized policy checks the mixture objective. Ten integral checks verify normalization and the density cap of the smooth example. The CARA audit compares separate recordwise convex minimization with 72 whole-policy epigraph programs, including direct contaminated payouts. The maximum discrepancy is below $4\times10^{-9}$; the 306 record optima and uniform bounds are recorded in the source archive.

\begin{figure}[htbp]
\centering
\includegraphics[width=\textwidth]{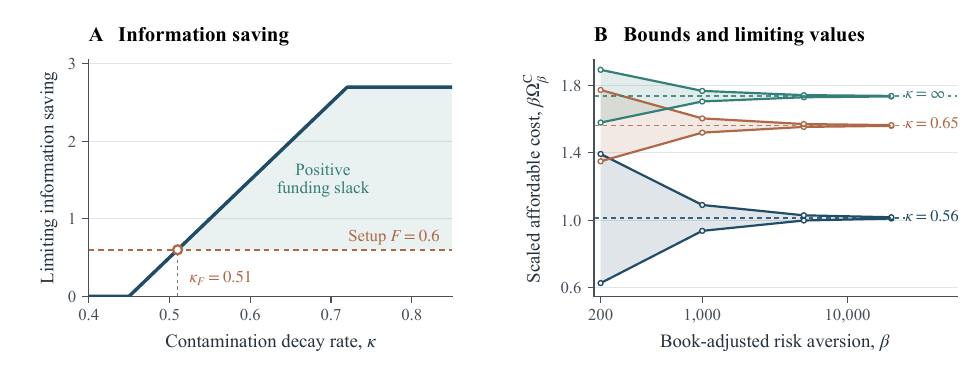}
\caption{CARA participation and the evidence budget. Synthetic inputs are $p=.1$, $\ell=.2$, $h=.8$, $M=10$, $F=.6$, and independent reports with error $.2$. Panel A plots the limiting state-information benefit $M\Delta_\kappa$ and setup cost. Positive slack begins at $\kappa=.51$. Panel B shows proved lower and upper bounds on $\beta\Omega^{\rm C}_\beta$ for this single report type with arbitrary integer sample count; dashed lines give the limits. Zero contamination is represented by $\kappa=\infty$.}
\label{fig:pricingrobustness}
\end{figure}

Figure~\ref{fig:pricingrobustness} uses one binary report type with $J=-\log[2\sqrt{.2\cdot.8}]$. For each integer sample count $m$, \eqref{eq:carasavingbound} bounds its net saving by
$M\min\{mJ/\beta,\Delta_\kappa\}-F\pm K/\beta$, with truncation at zero. For $F>K/\beta$, each bounding ratio is maximized at the integer immediately below or above $\beta\Delta_\kappa/J$. These two candidates supply proved bounds over all sample counts. The audit also checks them against a dense finite range; beyond the kink both bounds decrease. Sixteen parameter pairs include a region where setup cannot be financed.

\FloatBarrier
\section{A finite funding comparison and its measurement requirements}
\label{app:finitetest}
\subsection{Comparison using simultaneous bounds}
Suppose all bounds in Section~\ref{sec:finitetest} hold simultaneously. Then $B_\tau\leq B_+$. For every selected $t\in\mathcal T$,
\[
M\lambda(R^0_\tau-R^0_t)
\leq M\lambda(U_\tau-L_t)<F_-\leq F.
\]
Proposition~\ref{prop:hiddenproduction} applies at each such $t$. Minimizing its upper bounds gives \eqref{eq:finitecertificate}; without such a $t$, $\alpha_E\leq1/2$ still gives $\Omega^{\rm hid}\leq H_+[B_+]_+$. The reflected bound follows from $\alpha_E=O/2$. If $B_+\leq0$, positive-cost implementation is impossible. If $B_+>0$ but no finite $H_+$ is justified, the displayed restriction supplies no finite ceiling.

When the numerator in \eqref{eq:finiteobservable} is positive, any price up to $L^{\rm obs}$ satisfies
\[
F+P^E_\tau+L^{\rm obs} C
\leq F_++P^E_+ +L^{\rm obs}C_+\leq P^0_-\leq P^0_\tau.
\]
The plan is feasible, proving the lower bound. A nonpositive numerator gives only the trivial lower bound zero. Strictly separated bounds therefore establish strictly separated funding ceilings without solving either unrestricted optimization. Bounds selected after seeing data must hold simultaneously over the selected grid and other estimated inputs.

\subsection{A finite synthetic comparison}
Use the reversed-loadings model from Appendix~\ref{app:hiddenproduction}, with $p=.1$, $\ell=.2$, $h=.8$, $M=100$, $\lambda=.6$, $F=1$, and binary error $\varepsilon(e)=e^{-e}/2$. Then $V_*=16.2$ and $A=V_*-F=15.2$. At $\tau<p$, the static charge is $.55$ and $P^0_\tau=37$. The static curve is flat up to $t=p$, so the strict cutoff condition holds at $t=p$. Effort has grid spacing $d=.01$. Reducing any positive coordinate by $d$ multiplies every record probability by at most $e^d$; thus the finite-deviation version holds with
\[
H_g=(e^d-1)/d=1.0050167\ldots,\qquad
U^{\rm hid}=26H_g\frac{\tau}{.2-\tau}.
\]
This bound allows arbitrary finite panels and nonnegative payment menus within the reflected technology.

For enforceable acquisition, buy one test and follow its recommendation. Whenever $p\varepsilon<\tau<p$, its gross saving is $V_*[1-2p\varepsilon/\tau]$. The maximum fundable unit price within this fixed routing family solves
\[
\max_{e>0}\frac{[A-(pV_*/\tau)e^{-e}]_+}{e},\qquad
(pV_*/\tau)e^{-e}(e+1)=A.
\]
For $e>0$, the left side of the last equation is strictly decreasing from above $A$ to zero. The positive-price objective increases before its root and decreases after it. Its optimum is $A/(e+1)$. Evaluating the two neighboring grid points gives the best grid effort for this routing rule, and a feasible lower bound for unrestricted procurement.

\begin{center}
\begin{tabular}{rrrrr}
\toprule
$\tau$ & Test effort & Feasible procurement & Hidden upper bound & Separation\\
\midrule
.050 &1.78&5.470&8.710&No verdict\\
.025 &2.78&4.022&3.733&Yes\\
.010 &3.97&3.059&1.375&Yes\\
.005 &4.82&2.611&.670&Yes\\
.001 &6.71&1.971&.131&Yes\\
\bottomrule
\end{tabular}
\end{center}
All prices are per artificial effort unit. Use $L_t=R^0_t-.002$, $U_t=R^0_t+.002$, $F\in[.9,1.1]$, $H_+=1.05H_g$, and $C_+=1.02C$ for the perturbation calculation. Bound each displayed premium by its nominal value plus or minus $M\lambda(.002)=.12$. The cutoff still holds since $M\lambda(.004)=.24<.9$. These stated bounds give $L^{\rm obs}=2.915$ and $U^{\rm hid}=1.456$ at $\tau=.01$, but $3.823<3.953$ at $\tau=.025$.

The numerical audit uses 120 synthetic economy--tail cases, 360 independent ES linear programs, 120 one-test optimizations, and 120 feasible constructive contracts. It checks payout prices, the one-test formulas, grid choices, and the direction of the conservative bounds. Maximum discrepancy is below $1.3\times10^{-13}$.

\section{Finite CARA procurement with an explicit bound on sample counts}
\label{app:finitecara}
This calculation solves for the optimal sample count in Proposition~\ref{prop:carafunding} directly. Take one independent binary source type with error $q\in(0,1/2)$ and unit resource cost. Conditional on state zero or one, the number $k$ of positive records among $n$ has laws
\[
P_k=\binom{n}{k}q^k(1-q)^{n-k},\qquad Q_k=P_{n-k}.
\]
Let $f_\beta(g)=p e^{\beta[p+(1-p)g]}+(1-p)e^{\beta p(1-g)}$, as in Appendix~\ref{app:pricingrobustness}. Reflection and convexity imply that a symmetric allocation attains the minimum of the maximum of the two state moments: symmetrizing any rule weakly reduces that maximum. The optimized moment therefore follows by minimizing, separately for every $k$,
\[
\frac12\{P_k f_\beta(\ell+(h-\ell)a_k)
+Q_k f_\beta(h-(h-\ell)a_k)\},\qquad 0\leq a_k\leq1.
\]
The derivative is strictly increasing. The minimizer is an endpoint when the derivative has one sign throughout; otherwise it is the unique root of
\[
P_k f'_\beta(\ell+(h-\ell)a_k)
=Q_k f'_\beta(h-(h-\ell)a_k).
\]
It satisfies $a_{n-k}=1-a_k$. This optimizes routing after every count for a fixed $n$. Routing need not follow a classification threshold.

Let $V_n(\beta)$ be the resulting optimized premium saving and let
\[
V^{I}(\beta)=\frac M\beta
\log\frac{f_\beta((\ell+h)/2)}{f_\beta(\ell)}.
\]
Perfect state information bounds every $V_n$ from above. No count funds setup if $V^I\leq F$. Otherwise, after evaluating counts $1,\ldots,N$ and obtaining a positive feasible price $L$, every omitted count satisfies
\begin{equation}
\sup_{n>N}\frac{[V_n(\beta)-F]_+}{n}
\leq\frac{V^I(\beta)-F}{N+1}.
\label{eq:omittedcounts}
\end{equation}
Once this upper bound is below $L$, the finite search covers the full positive-integer optimum.

Figure~\ref{fig:finitecara} uses $M=10$, $F=.6$, $p=.1$, $\ell=.2$, $h=.8$ and $q=.2$, with no common-loss contamination. All inputs are synthetic and without units. The computation evaluates 110 risk-aversion values, uses 48 bisections for each routing coordinate and calculates moments in the log domain. The largest search evaluates 305 counts. Independent scalar root solving checks 20 parameter pairs, and 15 joint convex epigraph programs agree in price to less than $1.5\times10^{-12}$. The smallest numerical margin excluding omitted counts exceeds $1.2\times10^{-6}$.

The largest affordable price on the displayed grid is approximately $.09833$ at $\beta=11.65$, with 11 records selected from the declared source type.
\section{The price of enforceable delivery: finite calculation}
\label{app:enforceability}
Adding a deterministic fee to a fixed acquisition plan does not affect the conditional record or payout laws. Its complete expenditure is $K+F+\omega C+P^E_\tau$. The stated bounds put this expenditure at or below $P^0_\tau$ whenever $K\leq\underline K(\omega)$. The private exclusion follows from $\omega>U^{\rm hid}$. Both statements use the same covered book and resource price; the additional service enforces the stated acquisition plan and record delivery.

For the one-test illustration, write $V=\lambda M(1-p)(h-\ell)/2$, let $r$ be the radius of the normalized tail-charge envelopes, and let $c_C$ be the multiplier in $C_+=c_Ce$. Put
\[
A_-=V-F_+-2M\lambda r,\qquad c=\omega c_C,
\qquad D_\tau=pV/\tau.
\]
On the branch with $p\varepsilon(e)<\tau<p$, following the report gives the fee allowance
\begin{equation}
k(e,\tau)=A_- -D_\tau e^{-\kappa e}-ce.
\label{eq:feeeffort}
\end{equation}
If $p\varepsilon(e)\geq\tau$, the physical premium exceeds the static price, so no positive fee can be funded. Conversely, positivity of \eqref{eq:feeeffort} implies $D_\tau e^{-\kappa e}<A_-<V$, and hence belongs to the stated branch. The best certified fee within this routing family is thus the positive part of its maximum.

The function is strictly concave in effort. Its unconstrained maximizer is
\[
e^*(\tau)=\kappa^{-1}\log\!\left(\frac{\kappa pV}{\tau c}\right).
\]
On the positive grid $e\in\{d,2d,\ldots\}$, evaluate its two neighboring grid points, respecting the minimum $d$, and include the zero allowance from not acquiring. Values $e\geq A_-/c$ cannot support a positive fee because gross savings are at most $V$. This also supplies a finite range for an independent exhaustive grid check. The effort that maximizes the remaining budget generally differs from the effort that maximizes the affordable unit price in Appendix~\ref{app:finitetest}.

For a fixed positive fee $K$, the exact lower endpoint of this construction's certificate is
\begin{equation}
\tau_K=\min_{\substack{e\in d\mathbb N\\ce<A_--K}}
\frac{pV e^{-\kappa e}}{A_--K-ce}.
\label{eq:feetau}
\end{equation}
The set is finite; if empty, this construction cannot certify the fee. The logarithmic derivative of the displayed ratio changes sign once, at
$(A_--K)/c-1/\kappa$. Its neighboring admissible grid points therefore give the minimum. These statements concern $\tau<p$ and positive setup. In the reflected example the private upper bound is $H_+B_+\tau/(2p-\tau)$, so strict private exclusion holds at
\begin{equation}
\tau<\tau_H:=\frac{2p\omega}{\omega+H_+B_+}.
\label{eq:feeprivate}
\end{equation}
The cutoff condition required by the private bound remains valid because $2M\lambda r<F_-$. Consequently $[\tau_K,\min\{\tau_H,p\})$ is a sufficient interval for the comparison when nonempty.

For the main example use $r=.002$, $F_-=.9$, $F_+=1.1$, $H_+=1.05(e^{.01}-1)/.01$, $c_C=1.02$ and $\omega=2$. Then $A_-=14.86$, $c=2.04$, and $B_+=26.22$. With $K=3$, the grid minimum occurs at effort $4.81$ and yields
\[
\tau_K=.00644634338\ldots,\qquad
\tau_H=.01348203342\ldots.
\]
At $\tau=.01$, maximizing the fee allowance instead selects effort $4.37$, leaving $3.8956990\ldots$ before payment of the service fee.

The numerical audit checks 160 synthetic economy--tail cases against every grid effort below the analytic cost bound, 154 independent physical-payout ES linear programs, and 120 threshold calculations against their entire finite grids. The analytic effort optimum is checked separately by continuous scalar optimization. Maximum discrepancy is below $1.5\times10^{-14}$.

\clearpage
\begingroup
\linespread{1.0}

\endgroup
\end{document}


\setcounter{page}{34}
\begin{center}
{\LARGE Actuarial Pricing and Evidence Finance\\[3pt]for Correlated AI Risk}\\[8pt]
{\large A methods white paper}\\[5pt]
November 30, 2026
\end{center}

Price claims and evidence production jointly, combining the covered book, joint loss laws, tail pricing and acquisition incentives.

The worked portfolio has 1,000 one-year deployment layers and a total indemnity limit of \$1 million. At worst-1\%, planned private testing supports about \$1,857 per independent test, adaptive stopping \$5,059 and an enforceable threshold \$27,183.

\wsection{1. Define the covered book}
Fix the book identifier, horizon, deployment cohort and coverage schedule. Define risk units by covered losses and compare evidence choices on the same book.

\begin{tabular}{@{}>{\raggedright\arraybackslash}p{0.22\textwidth}>{\raggedright\arraybackslash}p{0.74\textwidth}@{}}
\toprule
\textbf{Ledger} & \textbf{Required fields}\\
\midrule
Exposure & Deployment and model version, task, active dates, volume, permissions and human intervention; include zero-event exposures.\\[5pt]
Dependency & Shared models, providers, tools, infrastructure, data and evaluation sources; version-change dates.\\[5pt]
Event and harm & Event identifier, affected deployments, onset, discovery, economic harm and attribution.\\[5pt]
Contract & Covered systems and parties, trigger, reporting basis, deductibles, limits, exclusions and defense costs.\\[5pt]
Claim development & Paid and reserved amounts, recoveries, settlement dates and coverage decisions.\\[5pt]
Evidence expense & Protocol, sample provenance, testing, labeling, verification, compensation, setup and financing.\\
\bottomrule
\end{tabular}

For claim $k$ on exposure $j$, use
\[
i_{jk}=C_{jk}\min\{(L_{jk}-d_j)_+,\ell_j\},
\]
where $L_{jk}$ is loss, $C_{jk}$ the coverage indicator, $d_j$ the deductible and $\ell_j$ the limit. Apply event definitions, aggregate limits and defense costs in contract order. Record technical failure, business harm, legal responsibility and indemnity separately. Compare quotes with identical triggers, limits, retentions and covered deployments.

\wsection{2. Specify joint loss and evidence laws}
Model frequency, conditional severity, coverage and dependence jointly. Retain shared-event identifiers and the exposure behind each rate. Adjust severity estimates for deductibles, limits, censoring, settlement delays and recoveries. Record pooled populations and effective sample sizes. Represent dependence with shared-event factors, networks or copulas; use joint incident data and structural restrictions to identify admissible laws.

\begin{tabular}{@{}>{\raggedright\arraybackslash}p{0.25\textwidth}>{\raggedright\arraybackslash}p{0.71\textwidth}@{}}
\toprule
\textbf{Uncertainty} & \textbf{Representation}\\
\midrule
Sampling & Parameter uncertainty under the declared sampling model and exposure records.\\[5pt]
Dependence & Joint laws consistent with observed margins, incidents and structural restrictions.\\[5pt]
Model and coverage & Alternative failure mechanisms, drift, severity processes and coverage outcomes.\\
\bottomrule
\end{tabular}

Knightian uncertainty is a set $\mathcal Q$ of admitted laws with no prior. Each law specifies losses, diagnostic accuracy, shared errors, their relation to claims and manipulation opportunities. Distinguish estimates, judgment and stress inputs; explicitly expand the common-loss events admitted.

\wsection{3. Price the complete liability}
Let $I$ be indemnity and $T$ producer compensation. The ex ante price is
\[
\Pi(Z)=\sup_{Q\in\mathcal Q}\rho^Q(Z),\qquad
\rho^Q(Z)=(1-\lambda)\E_Q Z+\lambda\ES^Q_{1-\tau}(Z),
\qquad Z=I+T,
\]
where $0\leq\lambda\leq1$ and $\tau$ is upper-tail probability. For a reference law $Q_0\in\mathcal Q$,
\[
\Pi(Z)=\E_{Q_0}Z+
\lambda\bigl(\ES^{Q_0}_{1-\tau}(Z)-\E_{Q_0}Z\bigr)
+\bigl(\Pi(Z)-\rho^{Q_0}(Z)\bigr).
\]
The terms are reference expected liability, its tail charge and a nonnegative model-uncertainty spread. Identify any additional capital or profit adjustment.

Let $\pi^0$ be the lowest baseline price with the same public information and financial opportunities, and $F$ the additional setup, reference evaluation and implementation cost. Funding requires
\[
F+\Pi(I+T)\leq\pi^0.
\]
Add testing costs under direct procurement; under private production, compensation covers them. Count each expense once, including liquidity and financing charges. The example uses one-period present values.

Consolidate insurer and reinsurer: an indemnity $I$ and recovery $R$ give total liability $(I-R)+R=I$. Add outside wealth and risk-bearing capacity to both comparisons. Report expected payouts, tail statistics, prices, reserves, limits, capital and evidence expense separately.

\wsection{4. Specify acquisition and reporting incentives}
Before acquisition, commit to coverage, architectures, public information, testing, routing and compensation. The producer acquires and reports information. Reports determine allocation; claims and verification determine settlement.

For a risk-neutral producer with stated beliefs, effort $e$, reporting rule $r$ and cost $C(e)$, implementation requires participation and
\[
\E[T(r^*(S),X,Y)\mid e^*]-C(e^*)
\geq \E[T(r(S),X,Y)\mid e]-C(e)
\]
for every feasible deviation. Here $Y$ is verification and $X$ contains settlement variables. Specify producer beliefs separately from the insurer's ambiguity set.

Specify whether acquisition is observed, stopping rules, record custody, system changes, label selection, verifier access, hedging and transfers. Sections 5--7 use planned batches; Sections 7A--7C allow adaptive stopping. Both fix test quality and require nonnegative compensation with no producer fees.

Price bonuses with claims, holding payment menus and financial access fixed. Include reference production in $F$ and specify its accuracy and dependence. The example observes the common-event indicator at settlement. Record each contract's acquisition and reporting policy, deviation checks, participation, complete price, budget slack and implementation strictness.

\wsection{5. A finite portfolio}
The book has $N=1{,}000$ one-year layers with zero deductibles, \$1,000 limits and at most one covered claim per layer. Each claim exhausts its layer; total indemnity is bounded by $M=\$1$ million. Allocation leaves coverage and operating invoices fixed.

Each deployment has claim probability $p=.02$. For common-pool fraction $g$,
\[
D_g=gN B+K_g,\qquad B\sim\operatorname{Bernoulli}(p),\qquad
K_g\sim\operatorname{Binomial}((1-g)N,p),
\]
with independent $B$ and $K_g$. Thus $I_g=\$1{,}000\,D_g$ and $\E I_g=Mp=\$20{,}000$. The common event generates simultaneous claims; the remainder is binomial.

Architectures A and B have common fractions $.2$ and $.8$, reversed across states, and share the common event. The insurer has no prior. A half-and-half allocation gives common fraction $.5$ and minimizes the worst-state static price. A larger common pool raises claims in convex order; the audit checks every integer pool size from 200 to 800.

A binary report routes the entire book to the recommended architecture. Test and payment inputs are:

\begin{center}
\begin{tabular}{@{}lr@{}}
\toprule
\textbf{Input} & \textbf{Value}\\
\midrule
Independent test accuracy & $u=.75$\\
Reference accuracy at settlement & $q=.90$\\
Setup and reference expense, $F$ & \$50,000\\
Maximum match bonus, $\bar b$ & \$200,000\\
Producer state probabilities & Equal\\
Producer preferences & Risk neutral\\
External subsidy and negative payments & None\\
Additional liquidity charge & None\\
\bottomrule
\end{tabular}
\end{center}
Each test independently observes the architectural state. The producer prefunds testing; allocation preserves marginal claim probabilities.

\wsection{6. Planned-batch funding ceilings}
With $n$ independent tests, majority reporting has error
\[
\alpha_n=\Pr\{\operatorname{Binomial}(n,u)<n/2\}
+\tfrac12\Pr\{\operatorname{Binomial}(n,u)=n/2\},
\qquad \alpha_0=\tfrac12.
\]
Transfers are $T=a+b\ind\{B=0,\,Y=r\}$, with $a\geq0$ and $0\leq b\leq\bar b$. The accuracy of the settlement reference $Y$ is $q$. Expected compensation per dollar of bonus is $A_n=(1-p)[q-(2q-1)\alpha_n]$.

Enforceable procurement chooses $a,b$ to cover testing cost $cn$ within budget. Private procurement also requires an optimal batch and report. Constant payments do not change effort incentives; the implemented bonus satisfies participation. Cash-only procurement uses a constant payment.

\begin{center}
\small
\begin{tabular}{@{}rrrrr@{}}
\toprule
$\tau$ & $\lambda$ & \textbf{Cash only} & \textbf{Enforceable, matched} & \textbf{Private, matched}\\
\midrule
0.020 & 0.50 & 23,500.00 & 47,000.00 & 13,428.55--13,428.58\\
0.010 & 0.50 & 7,898.65 & 15,797.31 & 1,856.57--1,856.58\\
0.005 & 0.50 & 5,235.56 & 10,471.11 & 789.20--789.21\\
0.001 & 0.50 & 3,062.87 & 6,125.74 & 138.59--138.60\\
0.010 & 0.25 & 1,247.02 & 1,662.70 & 120.43--120.44\\
0.010 & 0.75 & 15,788.75 & 43,453.37 & 6,307.74--6,307.75\\
0.010 & 0.10 & \multicolumn{3}{c}{Setup exceeds perfect-state saving}\\
\bottomrule
\end{tabular}
\normalsize
\end{center}

Values are dollars per independent test. Private intervals run from strict implementation to an upper bound within the routing and payment family. Endpoints are rounded outward from unrounded calculations. Perfect-information savings fall below setup cost in the last row.

At $c=\$1,500$ and $\lambda=.5$, planned private testing is funded at $\tau=.01$ and excluded at $\tau=.005$; enforceable procurement is funded at both. Adaptive stopping changes this comparison, as Section 7A shows. At fixed $\tau=.01$, increasing $\lambda$ raises the displayed feasible ceilings.

\wsection{7. Accounts and verification}
At $\lambda=.5$ and $\tau=.01$, the baseline price is \$266,238.52. Perfect state information reduces the claim-only price to \$119,571.52, saving \$146,667.00. Contracts at the planned-batch funding ceilings use that budget as follows.

\begin{center}
\small
\begin{tabular}{@{}lrrr@{}}
\toprule
\textbf{Quantity} & \textbf{Cash only} & \textbf{Enforceable, matched} & \textbf{Private, matched}\\
\midrule
Tests & 7 & 7 & 5\\
Unit test cost & 7,898.65 & 15,797.31 & 1,856.57\\
Guaranteed cash & 55,290.58 & 0.00 & 0.00\\
Match bonus & 0.00 & 133,764.78 & 89,811.50\\
Expected total compensation & 55,290.58 & 110,581.15 & 71,924.98\\
Testing resource cost & 55,290.58 & 110,581.15 & 9,282.85\\
Producer rent & 0.00 & 0.00 & 62,642.13\\
Price of claims and payments & 216,238.52 & 216,238.52 & 216,238.52\\
Fixed expense & 50,000.00 & 50,000.00 & 50,000.00\\
\bottomrule
\end{tabular}
\normalsize
\end{center}

Rent is expected compensation less testing cost, counted once in insurer liability. Columns differ in batch size and diagnostic error but share fixed expense and baseline budget.

Conditional binomial probabilities give the joint claims-and-bonus distribution. Indemnities lie on a \$1,000 grid, making price affine in $b$ between \$1,000 bonus breakpoints. The breakpoints and budget boundary solve enforceable payments; independent linear programs verify the optima.

For private acquisition, compare $bA_n-cn$ with every batch. The minimum bonus/cost ratio against smaller batches is
\[
r_n^- =\max_{k<n}\frac{n-k}{(1-p)(2q-1)(\alpha_k-\alpha_n)}.
\]
A slightly larger ratio makes incentives strict. A larger batch improves payoff by at most $b(1-p)(2q-1)\alpha_n-c(k-n)$, giving a finite deviation cutoff. Even batches are as accurate as the preceding odd batch but cost more.

Participation and $\rho\geq\E$ imply $c\leq(\pi^0-F-Mp)/n$, which bounds the batches not evaluated. Deleting two tests gives a sharper private bound: successive odd-batch accuracy increments have ratio $2(2k+1)u(1-u)/(k+1)<1$. Randomized batch selection cannot do better than the best deterministic payoff.

The audit checks 120 prices away from grid points, 15 payment linear programs, 52 reports at individual records, 78 effort deviations and 3,606 static allocations. Price discrepancies are below \$0.000001; independent unit-cost ceilings differ by less than \$0.002. A perfect-information bound certifies the infeasible row.

\wsection{7A. Adaptive testing}
Retain the book, states, test accuracy, reference, binary report, routing and payments. After each test, the producer continues or stops and reports. Rules may use the full history and randomization, with finite expected test count. Compensation depends on the final report and settlement variables. Liquidity is unrestricted; waiting has no separate cost.

\begin{center}
\small
\begin{tabular}{@{}rrrrr@{}}
\toprule
$\tau$ & $\lambda$ & \textbf{Planned private} & \textbf{Adaptive private} & \textbf{Enforceable threshold}\\
\midrule
0.020 & 0.50 & 13,428.55 & 13,428.55--13,428.58 & 47,000.00\\
0.010 & 0.50 & 1,856.57 & 5,058.64--5,058.65 & 27,182.65\\
0.005 & 0.50 & 789.20 & 2,722.98--2,723.00 & 21,050.71\\
0.001 & 0.50 & 138.59 & 494.58--494.59 & 14,588.22\\
0.010 & 0.25 & 120.43 & 426.77--426.78 & 3,375.27\\
0.010 & 0.75 & 6,307.74 & 10,690.89--10,690.91 & 61,816.59\\
0.010 & 0.10 & \multicolumn{3}{c}{Setup exceeds perfect-state saving}\\
\bottomrule
\end{tabular}
\normalsize
\end{center}

Values are dollars per independent test. Feasible planned private and enforceable values are rounded down. Adaptive intervals run from strict implementation to an upper bound allowing asymmetric stopping at indifference. Endpoints are rounded outward.

At $\lambda=.5$, adaptive stopping raises the worst-1\% private ceiling from \$1,857 to \$5,059 and the worst-0.5\% ceiling from \$789 to \$2,723. Both fund testing at \$1,500. The matched enforceable threshold supports at least \$27,182.65 at worst-1\% and \$21,050.71 at worst-0.5\%, exceeding the private upper bounds of \$5,058.65 and \$2,723.00.

With a 60-test cap and unit cost $c=\$1,500$, bonuses of about \$29,464.29 at $\tau=.01$ and \$74,107.14 at $\tau=.005$ induce globally optimal responses with errors $.1000000$ and $.0357143$. Budget slack exceeds \$26,185 and \$23,064; the maximum testing bill is \$90,000. Exact comparisons verify strict acquisition and stopping and unique reports on reachable histories.

\wsection{7B. Global stopping certificate}
Let $d$ count positive minus negative signals. Under the uniform prior, posterior odds are $r^d$, where $r=u/(1-u)=3$. Put $v=2u-1$ and $\gamma=(1-p)(2q-1)$. The producer minimizes
\[
\Pr\{\text{wrong report}\}+\eta\E N,
\qquad \eta=\frac{c}{b\gamma}>0.
\]
Immediate reporting has error $g(d)=(1+r^{|d|})^{-1}$; the next signal is positive with probability $(1-u)+v r^d/(1+r^d)$. The posterior suffices for each acquisition decision.

Stopping on first reaching $\pm k$ gives statewise error $a_k$ and expected count $m_k$:
\[
a_k=\frac1{1+r^k},\qquad
m_k=\frac{k}{v}\frac{r^k-1}{r^k+1},\qquad
a_0=\tfrac12,\quad m_0=0,\qquad
\delta_k=\frac{a_{k-1}-a_k}{m_k-m_{k-1}}.
\]
The sequence $\delta_k$ decreases strictly to zero. Interpolating expected count gives
\[
m(a)=\frac{(1-2a)\log[(1-a)/a]}{v\log r},\qquad
m''(a)=\frac1{v\log r\,a^2(1-a)^2}>0.
\]
Strict convexity orders the adjacent secant slopes.

For $\delta_{k+1}<\eta<\delta_k$, define
\[
V(d)=
\begin{cases}
a_k+\eta(m_k-m_{|d|}),& |d|<k,\\
g(d),& |d|\geq k.
\end{cases}
\]
Inside the boundaries, $V$ equals one test's cost plus expected continuation value, strictly below the stopping loss. At $d=k$, continuing costs more by
\[
\Pr\{d\mapsto k+1\}\,(m_{k+1}-m_k)(\eta-\delta_{k+1})>0.
\]
Reflection gives the lower-boundary result. Outside the boundaries, the posterior's conditional mean is unchanged, so continuing costs exactly $\eta$ more. Bounded values and finite expected count permit stopping and averaging the Bellman inequalities. These bound every proper history-dependent randomized deviation; the threshold policy attains the bound with a unique outcome law.

At $\eta\geq\delta_1$, immediate stopping is optimal and the no-acquisition price excludes setup funding. At $\eta=\delta_k$, optimal stopping includes indifference responses, covered by the following bound.

\wsection{7C. Financing and indifference}
For error $a$, bonus $b$ and report $\widehat\theta$, define $f_a(b)=\rho(I_a+b\ind\{B=0,Y=\widehat\theta\})$ and $B_0=\pi^0-F$. The affordable bonus cap is
\[
b_{\max}(a)=\sup\{b\in[0,\bar b]:f_a(b)\leq B_0\}.
\]
An empty set rules out funding. Price is nondecreasing and piecewise affine on the \$1,000 bonus grid. Constant cash consumes budget without changing effort incentives. The optimal bonus response satisfies participation.

Strict threshold $k$ supports unit prices approaching $b_{\max}(a_k)\gamma\delta_k$ from below. The contract giving the lower bound slightly reduces the bonus and sets $\eta=\delta_k/(1+10^{-6})$, giving strict implementation within the budget.

At $\eta=\delta_k$, a producer randomizes between stopping and continuing at $\pm(k-1)$ and stops by first hitting $\pm k$. Average statewise error is at least $a_k$, so one state's error lies in $[a_k,\bar a_k]$, where
\[
\bar a_k=\frac{r^{-(k-1)}(1-r^{-k})}{1-r^{-(2k-1)}}.
\]
For fixed $b$, the ES representation makes $f_a(b)$ concave in error mixture $a$. The worst-state price is therefore at least
\[
\min\{f_{a_k}(b),f_{\bar a_k}(b)\}.
\]
Multiplied by $\gamma\delta_k$, the larger feasible endpoint cap bounds unit cost for each boundary response. The displayed bounds are close to the strictly implemented contracts.

For omitted thresholds, the bonus cap gives $c\leq\bar b\gamma\delta_k$. Participation and $\rho\geq\E$ give $c\leq(B_0-Mp)/m_k$ under enforceable thresholds. Both searches have finite cutoffs because $\delta_k$ decreases and $m_k$ increases. Immediate uninformative reporting gives at least one state error in $[.5,1]$; both endpoint claim prices exceed the budget, excluding funding.

The audit uses 54 absorbing-chain solves, 277 exact rational Bellman-state checks, 16 independent complete-price checks and 3,782 finite-horizon recursion nodes. Another 348 exact reachable-node comparisons verify the capped policies. Maximum price discrepancy is below \$0.000001. These checks and analytic cutoffs certify the stated policy classes. \href{https://doi.org/10.3982/TE914}{Gerardi and Maestri (2012), Sections 2--3} establish the sequential acquisition precedent; this calculation prices the stopping rules within the complete insurance budget.

\wsection{8. Public evidence}
The \href{https://github.com/sierra-research/tau2-bench/tree/19f13ea3f5fba8b4c4d272d1353590f29dc53062/data/tau2/results/final}{pinned historical $\tau^2$-bench records} contain 2,624 trials on 164 airline and retail tasks across four model configurations. With the observed failure rates of each task fixed, admissible joint laws bound the retail failure across all configurations between 2.19\% and 7.68\%. The worst-5\% mean failure share ranges from $.860$ to $1$; the worst-1\% score equals $1$ throughout.

Each trial's finite, nonnegative agent and user costs equal its message totals. The audit preserves these values and the recorded code identifiers.

\begin{tabular}{@{}>{\raggedright\arraybackslash}p{0.28\textwidth}>{\raggedright\arraybackslash}p{0.68\textwidth}@{}}
\toprule
\textbf{Recorded quantity} & \textbf{Link required for underwriting}\\
\midrule
Benchmark reward & Covered event, economic harm, attribution and indemnity.\\[5pt]
Task-specific margins & Deployment joint law and exposure weights.\\[5pt]
Trial-seed labels & Common-event sampling design.\\[5pt]
Generation-cost metadata & Billing, preparation, adjudication, verification and financing expense.\\[5pt]
Repeated evaluations & State-specific precision--cost relation, including shared errors.\\
\bottomrule
\end{tabular}

\wsection{9. Deployment procedure}
Before collecting outcomes, fix the covered layer, cohort, public information, architecture menu and permitted decisions. Obtain matched quotes with and without evidence; record refusals and absent quotes.

\begin{tabular}{@{}>{\raggedright\arraybackslash}p{0.23\textwidth}>{\raggedright\arraybackslash}p{0.73\textwidth}@{}}
\toprule
\textbf{Stage} & \textbf{Deliverable}\\
\midrule
Specify & Covered-loss map, exposure cohort, allocation rules, payment menu and horizon.\\[5pt]
Estimate and stress & Joint laws, common-event scenarios and documented input provenance.\\[5pt]
Design evidence & Independent sampling, held-out evaluation, label provenance, verification and acquisition rules.\\[5pt]
Price and contract & Joint claims-and-compensation price, incentives, participation, liquidity and funding.\\[5pt]
Validate & Reproduced outputs, coverage comparisons, worst-case laws and complete deviation bounds.\\[5pt]
Monitor & Version changes, incidents, claim development, costs and verifier disagreements; preset review dates.\\
\bottomrule
\end{tabular}

Replay candidate configurations on the same archived incidents with independent loss assessment. Record selection, failed runs and exclusions; establish applicability to the deployment population. Track evaluation construction, technical calls, human review, reference production and supplier financing separately.

Identify the financing effect by varying whether acquisition is observed, holding coverage, routing, verification, payments and outside resources fixed. Record contracts and implementation outcomes. Use joint parameter bounds for incomplete information; reassess laws and contracts after material changes at specified decision dates. The outcome is funded evidence, baseline insurance alone or overlapping funding bounds.

\wsection{10. Contribution and reproduction}
Joint pricing of claims and acquisition incentives determines affordable evidence. The closest comparisons are:

\begin{tabular}{@{}>{\raggedright\arraybackslash}p{0.26\textwidth}>{\raggedright\arraybackslash}p{0.70\textwidth}@{}}
\toprule
\textbf{Reference} & \textbf{Related mechanism}\\
\midrule
\href{https://arxiv.org/html/2106.00839v2}{Bertsimas--Orfanoudaki (2022)} & Robust CVaR pricing with scenario-loss uncertainty.\\[5pt]
\href{https://www.mdpi.com/2227-9091/14/2/26}{Liu et al. (2026), Sections 4--5} & Frequency--severity, credibility, drift and tail-capital pricing.\\[5pt]
\href{https://arxiv.org/html/2605.25632v1}{Chen's runtime framework}; \href{https://arxiv.org/html/2606.16326v2}{mechanism paper} & Actuarial controls, reporting incentives, participation and budget balance.\\[5pt]
\href{https://www.aimspress.com/article/doi/10.3934/math.2026904}{Hu, Ren and Zhang (2026), Sections 2.3, 3.2--3.3} & Hidden security effort, type learning and self-selection.\\[5pt]
\href{https://papers.ssrn.com/sol3/papers.cfm?abstract_id=6399838}{S\'{a}nchez P\'{e}rez de Am\'{e}zaga et al., Sections 4--6; Appendices EC.E--EC.F} & Prediction-error tolerances, license fees, risk sharing, CVaR constraints, conformal calibration and the value of predictive accuracy.\\[5pt]
\href{https://oxfordisa.github.io/Schedule/}{Iravani et al. (2026)} & Compensation for confident errors and the scope of autonomous guarantees.\\
\bottomrule
\end{tabular}

The research archive contains planned and adaptive calculations, independent verifiers, tables, full-precision results and the cost-field audit. Its pinned fetcher checks benchmark hashes. The ES representation follows \href{https://doi.org/10.1016/S0378-4266(02)00271-6}{Rockafellar and Uryasev (2002)}; the data audit retains benchmark attribution and the MIT notice.

\Needspace{12\baselineskip}
\section*{Scope}
\addcontentsline{toc}{section}{Scope}
Results depend on the specified book, commitment, prefunding, signal laws, payments and acquisition rules. Large expected-loss savings, adaptive acquisition and other financing institutions change the problem. The ceilings concern private financing, not socially optimal safety spending. Zero setup costs and equality cases require separate analysis. CARA peaks need not be unique; limiting rates need not imply finite-parameter monotonicity. Numerical inputs are synthetic; optima, bounds and floating-point checks concern the stated contract families, not deployment estimates or general contract rankings. Application requires validated loss and evidence laws, independence, delivery costs, liquidity and simultaneous statistical coverage; uncapped obligations also require integrability and tail conditions. Benchmark scores and stored costs do not determine indemnities or total acquisition expense: generating code versions are unavailable, records predate task corrections, and four trials per configuration limit population inference. Advertised discounts are conditional. LLM is used for research assistance, reference-search, fact-check, lean4 verification, langauge polishing, and formatting.